\documentclass[reqno]{amsart}

\usepackage{lineno}
\usepackage[toc]{appendix}
\modulolinenumbers[5]
\usepackage{comment}
\usepackage{subfigure}
\usepackage{pifont}
\newcommand{\cmark}{\ding{51}}%
\newcommand{\xmark}{\ding{55}}%

\usepackage{graphicx}
\usepackage{amsmath,amssymb}
\usepackage{amsthm}
\usepackage{xcolor}
\usepackage{mathrsfs}
\usepackage{paralist}
\usepackage{multirow}
\usepackage[T1]{fontenc}
\usepackage[utf8]{inputenc}
\usepackage[english]{babel}
\DeclareMathAlphabet\mathbfcal{OMS}{cmsy}{b}{n}
\usepackage[figurename=Figure]{caption}
\usepackage{bbm}
\usepackage[normalem]{ulem}
\usepackage[percent]{overpic}
\usepackage{color}
\usepackage{tikz}
\usepackage{yhmath}

\usepackage{wrapfig}
\usepackage{float}
\usepackage{booktabs}
\usepackage{makecell}
\usepackage{subcaption}

\usepackage{hyperref}
\hypersetup{
    colorlinks=true,     
    linkcolor=red,       
    citecolor=green,     
    filecolor=magenta,   
    urlcolor=blue        
}

\newcommand{\ie}{\emph{i.e.}} 
\newcommand{\eg}{\emph{e.g.}} 

\newcommand{\del}[1]{}

\usepackage{authblk}

\usepackage{amsaddr}
\usepackage{siunitx}
        
\usepackage[a4paper,bindingoffset=0.0in,%
            left=1.0in,right=1.0in,top=1.in,bottom=1.in,%
            footskip=.4in]{geometry}

\title[CDI-LES]{CDI-LES: Interface-resolved LES of multiphase flows by integrating functional closure models with a conservative diffuse interface method}

\author{Niccol{\`o} Tonicello$^{1}$ and Shahab Mirjalili$^{2}$}
\email{ntonicel@sissa.it}
\address{$^1$ mathLab, Mathematics Area, SISSA, via Bonomea 265, I-34136 Trieste, Italy}
\address{$^2$ Department of Engineering Mechanics, KTH Royal Institute of  Technology, Stockholm, Sweden}

\begin{document}
\begin{abstract}
Large-Eddy Simulation (LES) of interfacial two-phase flows has been developed almost exclusively for sharp-interface methods, while its integration with diffuse-interface (phase-field) methods remains largely unexplored. In this work we study LES of turbulent two-phase flows within the conservative diffuse-interface framework, and we extend the energy-based eddy-viscosity closure of Saeedipour and Schneiderbauer~\cite{saeedipour2019new,saeedipour2021favre} so that it accounts for the conservative Allen--Cahn terms. The resulting eddy viscosity is obtained as the root of a cubic equation, solved algebraically. We first address the choice of the reference solution: using a one-dimensional analysis, we show that a Gaussian filter consistent with the interface thickness prescribed at the coarse level must be about five to six times wider than the nominal one. We then perform a-priori tests on DNS of droplets in decaying homogeneous isotropic turbulence, which show that the filtered Allen--Cahn terms are small compared with the unclosed transport term. At the same time, the Allen--Cahn terms computed on filtered variables are significantly far from equilibrium in a-priori analyses.  The deviation from equilibrium is expected and observed also in a-posteriori simulations performed on the same setting. The corrective closure based on the impact of the Allen--Cahn terms is finally assessed a-posteriori at resolutions of $64^3$ and $128^3$ against filtered DNS. Compared with the Smagorinsky model and the original Saeedipour--Schneiderbauer model, the proposed extension gives a total interfacial area and kinetic energy spectra closer to the reference, especially on the coarser grid and after the first breakup events. Overall, this work covers the foundations of LES of two-phase flows in the diffuse-interface setting, from the choice of filter and a-priori analysis to the a-posteriori assessment of closure models, and proposes a corrective strategy tailored to the interface-capturing technique.
\end{abstract}

\maketitle

\section{Introduction}\label{sec:introduction}
Turbulent two-phase flows are ubiquitous in natural and industrial systems, from liquid atomization and sprays to emulsions, bubble-column reactors, oil extraction and metallurgical processes such as continuous casting. In all these cases two immiscible fluids, separated by an interface, interact with turbulence over a wide range of length and time scales. Interface deformation, fragmentation and coalescence are tightly coupled with the turbulent motion: the flow field deforms the interface, while the interface, through surface tension, modifies how kinetic energy is produced, transferred and dissipated. This coupling leaves a clear signature on the energy cascade, as shown by the direct numerical simulations (DNS) of Trontin et al.~\cite{trontin2010direct}, and it modulates turbulence in dispersed systems such as emulsions~\cite{crialesi2022modulation}. Detailed DNS studies of droplets in homogeneous isotropic turbulence (HIT) have addressed droplet--turbulence interaction, breakage and coalescence~\cite{dodd2016interaction,mukherjee2019droplet,soligo2019breakage}, and the transfer of energy across scales in the presence of the interface has been analyzed in terms of enstrophy transport~\cite{saeedipour2023enstrophy}. Predicting such flows is relevant for many applications, yet it remains challenging.

Resolving all scales with DNS is feasible only for small domains and moderate Reynolds numbers, and Reynolds-averaged approaches are not accurate for highly unsteady two-phase flows dominated by small-scale interface fluctuations, such as droplet formation, breakup and coalescence~\cite{saeedipour2019large}. Large-Eddy Simulation (LES), which resolves the large scales and models the effect of the unresolved ones, is the natural intermediate option. Compared to single-phase flows, however, closure modeling for LES of interfacial multiphase flows remains in its early stages~\cite{klein2019large}. Filtering the governing equations, including the transport equation of the interface-tracking variable, produces several unclosed subgrid terms, and only the convective one is shared with single-phase LES; the others, related to surface tension and interface transport, arise from the two-phase nature of the flow~\cite{labourasse2007towards}. A-priori analyses of DNS data have shown that these terms cannot, in general, be neglected~\cite{labourasse2007towards,vincent2008numerical,larocque2010parametric,toutant2009jump}. The works of Labourasse et al.~\cite{labourasse2007towards}, Toutant et al.~\cite{toutant2008dns}, Ketterl and Klein~\cite{ketterl2018priori}, Klein et al.~\cite{klein2019large} and Saeedipour and Schneiderbauer~\cite{saeedipour2019new} have established the governing equations and proposed various subgrid-scale closure options, assessed a-priori on different configurations, from phase separation~\cite{vincent2018apriori} to primary breakup~\cite{ketterl2018priori}, interfacial subgrid terms~\cite{hasslberger2020priori} and shear-thinning liquid jets~\cite{abdelsayed2024toward}. These closures are either structural, such as approximate deconvolution~\cite{vincent2018apriori,saeedipour2019large}, or functional~\cite{shirani2006turbulence,liovic2012subgrid,ketterl2019aposteriori}. Among the latter, Saeedipour and Schneiderbauer~\cite{saeedipour2019new,saeedipour2021favre} noted that the usual eddy-viscosity concept assumes the strain rate to be the only production mechanism of subgrid turbulent kinetic energy, which is at best questionable in the presence of surface tension effects. They included the interfacial work of surface tension in the kinetic energy balance, obtaining a corrected eddy viscosity used to close all the subgrid terms. Assessed a-priori and then a-posteriori, this closure improved the prediction of energy spectra and droplet size distributions with respect to the Smagorinsky model.

Recent advances in LES of two-phase flows, including this one, have been driven almost exclusively by sharp-interface approaches, most notably the Volume-of-Fluid (VOF) methodology. Diffuse-interface (phase-field) methods, which represent the interface through a smooth order parameter, have been widely studied in the past decade, also in conservative forms~\cite{mirjalili2020conservative,mirjalili2021consistent,jain2022accurate,mirjalili2023assessment}, and have been used for DNS of multiphase turbulence, including HIT~\cite{soligo2019breakage,roccon5264052mhit36,jain2025stationary}. Their application, however, has largely been limited to laminar flows or DNS, rather than coarse-resolution LES of turbulent regimes. As a result, their integration within an LES framework remains largely unexplored. This matters because the additional terms introduced in phase-field methods, such as the conservative Allen--Cahn terms, can be viewed as interface-regularization strategies that are needed for stability and boundedness and act at the smallest resolved scales, precisely where the closure must operate. Discrepancies introduced there are expected to affect the accuracy and predictive capability of LES. Moreover, interface-capturing techniques that perform similarly in well-resolved flows are known to differ when topological changes occur~\cite{huang2024investigation,white2026effects}, so modeling choices validated for VOF cannot be transferred to diffuse-interface settings without assessment, and can be assumed to perform differently there. At the same time, the inherent regularization of phase-field formulations, together with their free modeling parameters, offers new opportunities for closure modeling that may reduce or even eliminate the need for additional subgrid-scale models. Given the rapidly increasing adoption of phase-field methodologies, there is a critical need for a systematic and rigorous assessment of their performance in coarse-resolution simulations of turbulent two-phase flows.

This work proposes an extension of the model of Saeedipour and Schneiderbauer~\cite{saeedipour2019new,saeedipour2021favre} within the framework of the conservative diffuse-interface approach, by explicitly taking into account the impact of the conservative Allen--Cahn terms on the flow dynamics. After deriving this model, the numerical studies are organized in three steps.

First, we address the choice of the reference solution. In LES, filtered DNS is the usual target, with a filter width tied to the grid spacing of the coarse simulation. In previous works on two-phase flows, this concept has been extended from the velocity field to the interface-capturing variable, typically the volume fraction in VOF methods~\cite{labourasse2007towards,vincent2008numerical}. For a sharp-interface variable, the filtering operation has a natural definition: the volume fraction in VOF methods is, by construction, the top-hat filtered phase indicator, so the filtered DNS and the coarse variable are directly comparable. For a diffuse-interface variable, which to the best of our knowledge has not been used in this context, no such correspondence exists: a generic filter applied to the DNS profile does not yield a profile with the interface thickness prescribed at the coarse level, so the target filter must be chosen to enforce this consistency. Using a simplified one-dimensional formulation, we optimize a Gaussian filter so that different levels of coarsening can be consistently related within the diffuse-interface description. This analysis requires no dynamic equations for the coarse-grained fields: it concerns only the filtering operation applied to DNS data.

Second, we perform a-priori tests on DNS of droplets in homogeneous isotropic turbulence (HIT). While the additional terms arising in the LES equations of two-phase flows have been studied before~\cite{labourasse2007towards,toutant2008dns,hasslberger2020priori}, our focus is on the interface-regularization terms specific to diffuse-interface methods, and on their magnitude relative to the other unresolved terms. These tests motivate the modeling choices of the next step, but they do not by themselves establish how a closure performs in an actual simulation.

Third, and most importantly, we carry out a-posteriori simulations of droplets evolving in decaying HIT, using our proposed model and compare the results against both a classical eddy-viscosity model (Smagorinsky~\cite{smagorinsky1963general}) and a model designed for two-phase flows, namely that of Saeedipour and Schneiderbauer~\cite{saeedipour2019new,saeedipour2021favre}.
A-posteriori testing is the decisive criterion here, since it captures the full coupling between the closure, the interface dynamics and the numerical discretization, which a-priori correlations cannot.

Overall, this work covers the foundations of LES of two-phase flows in the diffuse-interface setting, from the choice of filter and a-priori analysis to the a-posteriori assessment of closure models, thereby proposing a corrective strategy tailored to the interface-capturing technique.

The remainder of the paper is organized as follows. Section~\ref{sec:model} presents the conservative diffuse-interface model and its numerical discretization. Section~\ref{sec:setting} introduces the filtered equations and the functional closure models, and derives the proposed energy-based eddy viscosity. Section~\ref{sec:comp_approach} briefly presents the computational approach. Section~\ref{sec:results} addresses the choice of the filter for the diffuse-interface variable, describes the DNS dataset of droplets in decaying HIT, and reports both the a-priori analysis of the conservative Allen--Cahn terms and the a-posteriori simulations at $64^3$ and $128^3$ resolutions. The latter compare the three closures in terms of kinetic energy spectra, eddy-viscosity statistics, total interfacial area and droplet size distributions. Finally, conclusions are drawn in Section~\ref{sec:conclusions}.

\section{Conservative diffuse-interface model}\label{sec:model}
The conservative Allen--Cahn equation was introduced by Chiu and Lin~\cite{chiu2011conservative}, building on the works of Olsson and Kreiss~\cite{olsson2005conservative} and Sun and Beckermann~\cite{sun2007sharp}, to combine the second-order differential structure of the Allen--Cahn equation with global mass conservation. The resulting conservative diffuse-interface formulation has since been developed and extended in several directions, including consistent and bounded numerical schemes for incompressible flows~\cite{mirjalili2020conservative,mirjalili2021consistent}. Related diffuse-interface methods have also been applied to low-Mach multiphase flows with mass transfer and boiling flows~\cite{demou2022pressure,weber2026consistent}. Further developments include conservative diffuse-interface methods for compressible flows~\cite{jain2020conservative,jain2022accurate}, and high-order discretizations of Allen--Cahn-based diffuse-interface models~\cite{tonicello2024high,tonicello2025extension,collis2026robust}. These approaches have also enabled direct numerical simulations of turbulent two-phase flows, including droplet-laden homogeneous isotropic turbulence~\cite{soligo2019breakage,roccon2023phase,jain2025stationary}.
The governing equations for this incompressible two-phase setting consist of the continuity equation
\begin{equation}
    \frac{\partial u_{j}}{\partial x_{j}} = 0, 
\end{equation}
the phase field equation, known as the conservative diffuse interface or conservative Allen--Cahn equation~\cite{chiu2011conservative},
\begin{equation}
      \frac{\partial \phi}{\partial t} + \frac{\partial u_{j} \phi}{\partial x_{j}} =\frac{\partial}{\partial x_{j}} \bigg( \Gamma \bigg( \epsilon \frac{\partial \phi}{\partial x_{j}} - \phi(1-\phi) n_{j} \bigg) \bigg),  
      \label{eq:cdi}
\end{equation}
where $\phi$ is the phase field variable, with $\phi=0$ and $\phi=1$ representing the pure phases, $u_{j}$ is the $j$-th component of the velocity vector, $n_{j}$ is the $j$-th component of the normal vector defined as
\begin{equation}
n_{j} = \frac{\frac{\partial \phi}{\partial x_{j}}}{\sqrt{\frac{\partial \phi}{\partial x_{k}}\frac{\partial \phi}{\partial x_{k}}}},
\end{equation}
$\epsilon$ is the interface thickness parameter, and $\Gamma$ is the other free parameter controlling the strength of the right-hand side terms. In this work we use $\epsilon=\Delta$ and $\Gamma=(\sqrt{u_{k} u_{k}})_{\mathrm{max}}$, in accordance with~\cite{mirjalili2020conservative}, where $\Delta$ is the mesh resolution for the Cartesian mesh used for the simulation. This equation is coupled to the consistent momentum transport~\cite{mirjalili2021consistent}:
\begin{equation}
    \frac{\partial \rho u_{i}}{\partial t} + \frac{\partial}{\partial x_{j}} \big( (\rho u_{j}-s_{j}) u_{i} \big) = - \frac{\partial p}{\partial x_{i}} + \frac{\partial }{\partial x_{j}} \bigg ( 2 \mu S_{ij} \bigg ) +\sigma n_{i} \kappa \delta_{S},
    \label{eq:momentum}
\end{equation}
where $p$ is the pressure field, $\rho$ is the density field computed via
\begin{equation}
\rho = \rho_{1}\phi + \rho_{2}(1-\phi),
\end{equation}
$\mu$ is the fluid viscosity, computed via 
\begin{equation}
\mu = \mu_{1}\phi + \mu_{2}(1-\phi),
\end{equation}
$S_{ij}$ is the $i,j$-th entry of the symmetric part of the velocity gradient 
\begin{equation}
S_{ij} = \frac{1}{2}\bigg( \frac{\partial u_{i}}{\partial x_{j}}+\frac{\partial u_{j}}{\partial x_{i}}\bigg),
\end{equation}
$\kappa$ is the interface curvature computed via 
\begin{equation}
\kappa = -\frac{\partial n_{j}}{\partial x_{j}},
\end{equation}
$\sigma$ is the surface tension coefficient, $s_{j}$ is the $j$-th component of the mass-momentum consistency correction flux, given by 
\begin{equation}
s_{j} = (\rho_{1}-\rho_{2})R_{j},
\end{equation}
where $R_{j}$ is the $j$-th component of the term inside the divergence of the right-hand side of equation \eqref{eq:cdi}, and 
\begin{equation}
\delta_{S}= \sqrt{\frac{\partial \phi}{\partial x_{k}}\frac{\partial \phi}{\partial x_{k}}}.
\end{equation}

\section{Large-Eddy Simulations of two-phase flows}\label{sec:setting}
Deriving the governing equations for LES of two-phase flows requires the introduction of an appropriate filtering operator which is responsible for the scale separation between large and small scales. Of course, this operator is central in the more general setting of Large-Eddy Simulations of any kind of flow. Such an operator, applied to a general variable $\psi$, is defined as:
\begin{equation}
    \overline{\psi} (\textbf{x}) = G * \psi = \int \psi(\textbf{y})G(\textbf{x}-\textbf{y})d\textbf{y},
\end{equation}
where $\overline{\psi}$ denotes the filtered variable $\psi$ which is characterized by only large-scale motions, the operation $*$ denotes the convolution operator and $G$ is the kernel of the filtering procedure.

When density variations are significant within the turbulent flow, another relevant filtering definition is commonly employed:
\begin{equation}
    \widetilde{\psi} = \frac{\overline{\psi \rho}}{\overline{\rho}}.
\end{equation}
Such a definition is referred to as \emph{Favre}-filtering and although historically introduced for compressible single-phase flows, it was shown to be a suitable choice also for two-phase flows (see in particular \cite{labourasse2007towards}). In fact, although density might be constant within each phase when incompressible flows are considered, it can vary between the two phases.

The general filtering operation $\overline{(\cdot)}$ is then applied to the governing equations, leading to the following system of equations:
\begin{align}
    \frac{\partial \overline{\phi}}{\partial t} + \widetilde{u}_{j} \frac{\partial \overline{\phi}}{\partial x_{j}} &=\tau^{\phi u}, \label{eq:vof} \\
    \frac{\partial \widetilde{u}_{j}}{\partial x_{j}} & = \tau^{\mathrm{div}}, \label{eq:div} \\
    \frac{\partial \overline{\rho} \widetilde{u}_{i}}{\partial t} + \frac{\partial \overline{\rho} \widetilde{u}_{i} \widetilde{u}_{j}}{\partial x_{j}} &= - \frac{\partial \overline{p}}{\partial x_{i}} + \frac{\partial }{\partial x_{j}} \bigg ( 2 \overline{\mu} \widetilde{S}_{ij} \bigg ) +\sigma \widehat{n}_{i} \widehat{\kappa} \widehat{\delta}_{S} - \frac{\partial}{\partial x_{j}} (\tau^{\mathrm{conv}}_{ij}+\tau^{\mathrm{diff}}_{ij}) + \tau^{\mathrm{surf}}_{i}  \label{eq:mom},
\end{align}
where we use the notation $\widehat{(\cdot)}$ as a non-linear function of the filtered variables (which is then different from the filtered function itself). In particular:
\begin{align}
    \widehat{n}_{i} = \frac{\frac{\partial \overline{\phi}}{\partial x_{i}}}{\sqrt{\frac{\partial \overline{\phi}}{\partial x_{j}}\frac{\partial \overline{\phi}}{\partial x_{j}}}}, \quad \widehat{\kappa} = -\frac{\partial \widehat{n}_{j}}{\partial x_{j}}, \quad \mathrm{and} \quad \widehat{\delta}_{S} = \sqrt{\frac{\partial \overline{\phi}}{\partial x_{j}}\frac{\partial \overline{\phi}}{\partial x_{j}}}.
\end{align}

Due to the non-linearity of many terms, the filtered equations cannot be fully written as dependent on primitive filtered variables. In particular, a certain number of \emph{unclosed} terms appear:
\begin{align}
    \tau^{\phi u} &= - \bigg( \overline{\frac{\partial \phi}{\partial x_{j}} u_{j}} - \frac{\partial \overline{\phi}}{\partial x_{j}}\widetilde{u}_{j} \bigg), \\
    \tau^{\mathrm{div}} &= \frac{\rho_{1}-\rho_{2}}{\overline{\rho}} \bigg( \overline{\frac{\partial \phi}{\partial x_{j}} u_{j}} - \frac{\partial \overline{\phi}}{\partial x_{j}}\widetilde{u}_{j} \bigg) , \\
    \tau^{\mathrm{conv}}_{ij} &=\overline{\rho}(\widetilde{u_{i}u_{j}}-\widetilde{u}_{i}\widetilde{u}_{j}),\\
    \tau^{\mathrm{diff}}_{ij} & = \overline{2 \mu S_{ij}}- 2\overline{\mu} \widetilde{S}_{ij}, \\
    \tau^{\mathrm{surf}}_{i} & = \sigma \overline{n_{i}\kappa \delta_{S}}-\sigma \widehat{n}_{i} \widehat{\kappa} \widehat{\delta}_{S}.
\end{align}
Notice that we did not consider the phase field terms (\ie, the right-hand side of equation \ref{eq:cdi}) in this derivation. This is because we consider the nature of these terms to be numerical, enabling interface capturing.  The idea is similar to what is classically done in LES for compressible flows, where although it is necessary for the stability/accuracy of the numerical simulation, the specific shock-capturing technique is usually not included in the set of governing equations used for LES. This is also to fairly compare techniques which live directly at the discretized level, such as VOF or WENO schemes for interface- and shock-capturing techniques respectively, to techniques based on additional terms in the equations, such as diffuse-interface or artificial viscosity/diffusivities approaches. Indeed, the validity/appropriateness of this assumption will be verified in Section \ref{sec:apriori}.

\subsection{Functional closure models}
Following the works by Saeedipour and Schneiderbauer~\cite{saeedipour2019new,saeedipour2021favre} we aim at constructing a particular type of eddy-viscosity closure which takes into account not only the role played by surface tension but also the implicit interfacial dynamics associated with the additional conservative Allen--Cahn terms. For a given eddy-viscosity closure, which will be introduced in more detail in later sections, Saeedipour and Schneiderbauer considered the following closures:
\begin{align}
    \tau^{\mathrm{conv}}_{ij} & \approx -2 \overline{\rho} \nu_{t} \widetilde{S}_{ij}, \label{eq:tauconv} \\
    \tau^{\phi u} & \approx \frac{\nu_{t}}{\mathrm{Sc}_{t}} \frac{\partial^{2} \overline{\phi}}{\partial x_{j} \partial x_{j}} ,\label{eq:tauphiu} \\
    \tau^{\mathrm{div}} & \approx -\frac{ \rho_{1}-\rho_{2}}{\overline{\rho}} \tau^{\phi u}, \label{eq:taudiv} \\
    \tau^{\mathrm{surf}}_{i} &\approx C_{st} \sigma \bigg( \frac{\nu_{t}}{\nu}\bigg)^{1/2}\widehat{\kappa}\widehat{n}_{i}\widehat{\delta}_{S},     \label{eq:tausurf} \\
    \tau^{\mathrm{diff}}_{ij} & \approx 0
\end{align}
where $C_{st}$ and $\mathrm{Sc}_{t}$ are the parameters of the model. In agreement with previous works~\cite{saeedipour2019new,saeedipour2021favre} we set $C_{st}=6$ and $\mathrm{Sc}_{t}=1$.

Before moving forward with the derivations, it is worth highlighting what changes when a diffuse-interface approach is employed. The equations considered above are those classically used with VOF, where no additional terms appear and the interface-capturing technique acts only through the advection and reconstruction of the interface. For well-resolved interfacial dynamics at the DNS level, we expect the role of the interface-capturing technique to be negligible (as verified in Section~\ref{sec:apriori}). On coarse grids, instead, the interface is under-resolved and the diffuse-interface approach can have a significant influence. Consequently, in the following sections we modify equation~\eqref{eq:tauphiu} so that the interface-capturing approach is included in the modeling:
\begin{equation}
    \tau^{\phi u}_{\mathrm{TM}} \approx \frac{\nu_{t}}{\mathrm{Sc}_{t}} \frac{\partial^{2} \overline{\phi}}{\partial x_{j} \partial x_{j}} + \frac{\partial}{\partial x_{j}} \bigg( \Gamma \bigg( \epsilon \frac{\partial \overline{\phi}}{\partial x_{j}} - \overline{\phi}(1-\overline{\phi}) \widehat{n}_{j} \bigg)\bigg),
\end{equation}
meaning that, in addition to the classical diffusion-like closure for the transport of the phase field, we consider also the additional conservative Allen--Cahn terms as some kind of closure. Another possible interpretation of why these terms should be included lies simply in their importance for the stability and accuracy of the simulation itself: for any simulation employing a conservative diffuse-interface approach, these terms will be present on the right hand side as otherwise the simulation performed using non-dissipative central spatial schemes would either provide non-physical results due to dispersion errors (e.g., unbounded phase field, negative densities) or poorly resolved interfacial dynamics (bad approximation of curvature and/or normal vectors). It is worth highlighting that in the above equation we included the conservative Allen--Cahn terms as this is the approach employed in the solver used for this work. However, as long as the diffuse-interface approach involves an explicit additional term on the right-hand side of the phase field equation (see equation \ref{eq:cdi}), this can be included in the SGS modeling approach. For example, the same concept can be applied to Cahn--Hilliard models and variations of the conservative Allen--Cahn approach such as the Accurate Conservative Diffuse Interface (ACDI) formulation~\cite{jain2022accurate}.

If we include such terms, similar to the work by Saeedipour and Schneiderbauer, we obtain a new set of closure models where the only unknown is, indeed, the eddy-viscosity itself. The derivation of this extension is the topic of the next section.

\subsection{Two-phase turbulent kinetic energy balance: energy-based eddy-viscosity closure}
The Boussinesq eddy-viscosity hypothesis assumes that the subgrid-scale stresses are linearly related to the resolved rate-of-deformation tensor through an eddy-viscosity, which has the dimensions of a velocity multiplied by a length. The rationale is that the subgrid scales act mainly as a sink for the resolved energy, draining it along the cascade. The eddy-viscosity is therefore commonly modeled from the subgrid turbulent kinetic energy and a characteristic mixing length.

In two-phase flows, however, surface tension changes how kinetic energy is produced, transferred and dissipated, so this picture is no longer accurate. Trontin et al.~\cite{trontin2010direct} showed this in DNS of single- and two-phase homogeneous isotropic turbulence: the interface leaves a clear signature on the energy transfer towards small scales. At low wavenumbers, large-scale deformation and breakup of the interface extract kinetic energy from the flow via surface-tension forces. This energy is then returned to the flow at smaller scales, for instance during interfacial events such as droplet coalescence. As a consequence, the high-wavenumber range, which normally lies in the dissipation range, carries more energy than in the single-phase cascade. An eddy-viscosity closure for two-phase flows must therefore account for this additional energy contribution.

To this end, we follow the path of Saeedipour and Schneiderbauer~\cite{saeedipour2019new,saeedipour2021favre}. First, we derive the turbulent kinetic energy balance for two-phase flows. Second, as in the classical derivation of the Smagorinsky model, we assume a balance between production and dissipation of turbulent kinetic energy and include the contribution of the surface tension forces in this balance. Up to this point, our analysis coincides with theirs. The difference lies in the final step: to represent the contribution of surface tension, we use a different term that accounts for the conservative Allen--Cahn terms of the diffuse-interface formulation. This leads to a different equation for the eddy-viscosity.

It is possible to derive the following balance of turbulent kinetic energy for a two-phase turbulent flow:
\begin{align}
 \frac{\partial \overline{\rho} K }{\partial t} + \frac{\partial \overline{\rho} K \widetilde{u}_{j}}{\partial x_{j}} = & -\overline{\rho} \widetilde{u_{i}^{\prime \prime}u_{j}^{\prime \prime}} \frac{\partial \widetilde{u}_{i}}{\partial x_{j}}  \notag \\ 
 & -\overline{2\mu S_{ij} \frac{\partial u_{i}^{\prime \prime}}{\partial x_{j}}} -\frac{\partial}{\partial x_{j}}\bigg(\overline{ \rho u_{i}^{\prime \prime} u_{i}^{\prime \prime}u_{j}^{\prime \prime}} +\overline{2 \mu S^{\prime \prime}_{ij} u_{i}^{\prime \prime} } \bigg) - \overline{u_{j}^{\prime \prime} \frac{\partial p}{\partial x_{j}}} \\
 &+ \sigma \bigg ( \overline{u_{j}(\kappa n_{j} \delta_{S})}-\widetilde{u}_{j}\overline{\kappa n_{j}\delta_{S}}\bigg), \notag
\end{align}
where $K=1/2 (u^{\prime \prime}_{k}u^{\prime \prime}_{k})$ is the turbulent kinetic energy and $\psi^{\prime \prime}:=\psi-\widetilde{\psi}$ are the sub-filter fluctuations with respect to the Favre-filtering. The above equation shares many characteristics of the classical balance of turbulent kinetic energy in single-phase turbulent flows. In fact, for constant densities between the two phases and null surface tension forces, we get exactly the same single-phase formulation. In addition to the classical production and dissipation terms which are present in the single-phase balance of turbulent kinetic energy, we obtain an explicit expression for the impact of surface tension on the overall budget.

With the aim of proposing a closure for this contribution, we can recast the effect of surface tension in the balance of turbulent kinetic energy as
\begin{equation}
    P_{\sigma} = \sigma \bigg ( \overline{u_{j}(\kappa n_{j} \delta_{S})}-\widetilde{u}_{j}\overline{\kappa n_{j}\delta_{S}}\bigg)  \approx \sigma \widehat{\kappa} \bigg ( \overline{u_{j}n_{j} \delta_{S}}-\widetilde{u}_{j}\overline{n_{j}\delta_{S}}\bigg) = \sigma \widehat{\kappa} \bigg( \overline{\frac{\partial \phi}{\partial x_{j}} u_{j}} - \frac{\partial \overline{\phi}}{\partial x_{j}}\widetilde{u}_{j} \bigg)=-\sigma \widehat{\kappa}\tau^{\phi u},
\end{equation}
where we used $\kappa \approx \widehat{\kappa}$ as in \cite{saeedipour2019new,saeedipour2021favre} and $n_{i}\delta_{S} = \partial \phi/\partial x_{i}$.

This represents a rather interesting result in terms of turbulence modeling guidelines for LES of two-phase flows: the particular choice of closure in the transport equation of the phase field, in fact, has a direct influence on the dynamics of turbulent kinetic energy via $P_{\sigma}$. So, while Saeedipour and Schneiderbauer simply used the approximation
\begin{equation}
    P_{\sigma} \approx -\sigma \widehat{\kappa}\tau^{\phi u} \approx -\sigma \widehat{\kappa} \frac{\nu_{t}}{\mathrm{Sc}_{t}} \frac{\partial^2 \overline{\phi}}{\partial x_{j} \partial x_{j}},
\end{equation}
in the present work, we also include the influence of the conservative Allen--Cahn terms as:
\begin{equation}
    P_{\sigma} \approx -\sigma \widehat{\kappa}\tau^{\phi u} \approx -\sigma \widehat{\kappa} \bigg( \frac{\nu_{t}}{\mathrm{Sc}_{t}} \frac{\partial^2 \overline{\phi}}{\partial x_{j} \partial x_{j}} + \frac{\partial}{\partial x_{j}} \bigg( \Gamma \bigg( \epsilon \frac{\partial \overline{\phi}}{\partial x_{j}} - \overline{\phi}(1-\overline{\phi}) \widehat{n}_{j} \bigg) \bigg) \bigg).
    \label{eq:Psigma}
\end{equation}

Starting from the approximation of equation \eqref{eq:Psigma}, analogous to Saeedipour and Schneiderbauer, we can impose a balance between production and dissipation in order to compute the eddy-viscosity:
\begin{equation}
    P_{k} + P_{\sigma} = E,
\end{equation}
where $P_{k}= 2 \overline{\rho} \nu_{t} \widetilde{S}_{ij}\widetilde{S}_{ij}$ and $E=\overline{\rho} \varepsilon$. The latter is the turbulent dissipation rate which can be expressed by the mixing-length model $E=\overline{\rho}C_{\varepsilon}K^{3/2}/l_{m}$. If we use these approximations, in addition to the relation $\nu_{t}=l_{m} K^{1/2}$ we can derive the following equation:
\begin{equation}
    2 \overline{\rho} \nu_{t} \widetilde{S}_{ij} \widetilde{S}_{ij} -\sigma \widehat{\kappa} \frac{\nu_{t}}{\mathrm{Sc}_{t}} \frac{\partial^{2}\overline{\phi}}{\partial x_{i} \partial x_{i}} - \sigma \widehat{\kappa} \frac{\partial}{\partial x_{j}}\bigg( \Gamma \bigg( \epsilon \frac{\partial \overline{\phi}}{\partial x_{j}} - \overline{\phi}(1-\overline{\phi}) \widehat{n}_{j} \bigg) \bigg) = \overline{\rho} C_{\varepsilon}\frac{\nu_{t}^{3}}{l_{m}^{4}},
    \label{eq:nut}
\end{equation}
which represents a third-order equation in $\nu_{t}$. We can notice in equation \eqref{eq:nut} a certain hierarchy in the closure models. In the degenerate single-phase case where no surface tension is present and the density ratio is set to unity, the eddy-viscosity model coincides with the classical Smagorinsky model:
\begin{equation}
    \nu_{t}^{\mathrm{Smag}}=\frac{l_{m}^{2}}{\sqrt{C_{\varepsilon}}} \big( 2 \widetilde{S}_{ij}\widetilde{S}_{ij} \big)^{1/2}.
    \label{eq:nuSmag}
\end{equation}
Instead, for non-zero values of $\sigma$ but $\Gamma=0$ (i.e., no conservative Allen--Cahn terms) we obtain the same model proposed by Saeedipour and Schneiderbauer:
\begin{equation}
    \nu_{t}^{\mathrm{SS}}=\frac{l_{m}^{2}}{\sqrt{C_{\varepsilon}}} \bigg(2\widetilde{S}_{ij}\widetilde{S}_{ij}-\frac{\sigma}{\overline{\rho}\; \mathrm{Sc}_{t}} \widehat{\kappa} \frac{\partial^2 \overline{\phi}}{\partial x_{j} \partial x_{j} } \bigg)^{1/2},
    \label{eq:mahdi}
\end{equation}
where by $\nu_{t}^{\mathrm{SS}}$ we denote the eddy-viscosity model proposed by Saeedipour and Schneiderbauer.

In both the above equations the value of $C_{\varepsilon}$ is chosen so that we recover a value of the Smagorinsky constant of $C_{s}=0.1$ and $l_{m}$ is simply set to $\Delta$. Although equation \eqref{eq:nut} does not admit an analytical solution, it is possible to obtain an algebraic resolution procedure based on Cardano's method for the depressed cubic. Equation~\eqref{eq:nut} can be rearranged in the canonical depressed cubic form (no quadratic term), since it is already expressed purely in terms of $\nu_t$, $\nu_t^{0}$
and $\nu_t^{3}$:
\begin{equation}
    \nu_t^3 + p\,\nu_t + q = 0,
    \label{eq:depressed_cubic}
\end{equation}
with
\begin{align}
    p &= -\frac{l_m^4}{C_\varepsilon}\left(2\widetilde{S}_{ij}\widetilde{S}_{ij}
         - \frac{\sigma\widehat{\kappa}}{\overline{\rho}\,\mathrm{Sc}_{t}} \frac{\partial^2 \overline{\phi}}{\partial x_{j} \partial x_{j}} \right), \\[4pt]
    q &= \frac{l_m^4}{\overline{\rho}\,C_\varepsilon}\,\sigma\widehat{\kappa} \frac{\partial}{\partial x_{j}} \bigg(
         \Gamma\bigg(\epsilon\frac{\partial\overline{\phi}}{\partial x_j}
         -\overline{\phi}(1-\overline{\phi})\widehat{n}_j\bigg ) \bigg).
    \label{eq:pq_coeffs}
\end{align}
The nature of the roots of equation~\eqref{eq:depressed_cubic} is governed by the discriminant
\begin{equation}
    D = \frac{q^2}{4} + \frac{p^3}{27}.
    \label{eq:discriminant}
\end{equation}
When $D \geq 0$, a single real root exists and is obtained directly from Cardano's formula,
\begin{equation}
    \nu_t = \sqrt[3]{-\frac{q}{2}+\sqrt{D}} + \sqrt[3]{-\frac{q}{2}-\sqrt{D}}.
    \label{eq:cardano_root}
\end{equation}
When $D < 0$ (necessarily $p<0$), three distinct real roots exist, and it is numerically preferable to use the equivalent
trigonometric form,
\begin{equation}
    \nu_t^{(n)} = 2\sqrt{-\frac{p}{3}}\,
    \cos\!\left(\frac{1}{3}\arccos\!\left(\frac{3q}{2p}\sqrt{\frac{-3}{p}}\right)
    - \frac{2\pi n}{3}\right), \qquad n=0,1,2.
    \label{eq:trig_roots}
\end{equation}
Among the (up to three) real roots, the physically admissible one is selected as the one that is non-negative and reduces continuously to the classical Smagorinsky limit as $\sigma \to 0$ (\ie, in the single-phase limit). It can be verified that this branch coincides with $\max_k \nu_t^{(k)}$ when $p<0$, and with the (unique, vanishing) Cardano root when $p>0$, so no ad hoc case distinction is required beyond the sign of $D$. We denote this eddy-viscosity by $\nu_{t}^{\mathrm{TM}}$ after Tonicello and Mirjalili.

\subsection{Employed closure models: notation and characterization}
\label{sec:models_summary}
Before moving on to the results section, for the sake of clarity, we summarize the models used in this work and the additional modeling choices. First of all, the dataset considered in this work is entirely composed of simulations with unit density ratio. Consequently, the only relevant closures in equations \eqref{eq:vof}, \eqref{eq:div} and \eqref{eq:mom} are $\tau^{\phi u}$, $\tau^{\mathrm{conv}}$ and $\tau^{\mathrm{surf}}$. These are approximated as:
\begin{align}
    \tau^{\mathrm{conv}}_{ij} & \approx -2 \overline{\rho} \nu_{t} \widetilde{S}_{ij}, \label{eq:tauconv2} \\
    \tau^{\phi u} & \approx \frac{\nu_{t}}{\mathrm{Sc}_{t}} \frac{\partial^{2} \overline{\phi}}{\partial x_{j} \partial x_{j}} + \frac{\partial}{\partial x_{j}} \bigg( \Gamma \bigg( \epsilon \frac{\partial \overline{\phi}}{\partial x_{j}} - \overline{\phi}(1-\overline{\phi}) \widehat{n}_{j} \bigg)\bigg) ,\label{eq:tauphiu2} \\
    \tau^{\mathrm{surf}}_{i} &\approx C_{st} \sigma \bigg( \frac{\nu_{t}}{\nu}\bigg)^{1/2}\widehat{\kappa}\widehat{n}_{i}\widehat{\delta}_{S}.     
    \label{eq:tausurf2}
\end{align}
The additional parameters such as $C_{st}$ and $\mathrm{Sc}_{t}$ are set to $6$ and $1$ respectively. We include in Appendix \ref{app:sens} a sensitivity analysis on the $C_{st}$ constant which has a particularly impactful influence on the overall interfacial dynamics.

It is then interesting to notice that the various models herein considered differ only in the way the eddy-viscosity in the above terms is computed. In Table \ref{tab:models}, for each model, we present the equations and the physical effects that are instilled into $\nu_t$, and also introduce some convenient notation to distinguish between them.
\begin{table}[htbp]
    \centering
    \caption{Comparison of the closure models and the physical effects included in calculation of the eddy viscosity for each formulation.}
    \begin{tabular}{llcccc}
        \toprule
        Closure model & Notation & Equation & Convection &
        Surface tension & CDI \\
        \midrule
        Smagorinsky & $\nu_{t}^{\mathrm{Smag}}$ & \eqref{eq:nuSmag} & \cmark & \xmark & \xmark \\
        Saeedipour and Schneiderbauer & $\nu_{t}^{\mathrm{SS}}$ & \eqref{eq:mahdi} & \cmark & \cmark & \xmark \\
        Tonicello and Mirjalili & $\nu_{t}^{\mathrm{TM}}$ & \eqref{eq:nut} & \cmark & \cmark & \cmark \\
        \bottomrule
    \end{tabular}
    \label{tab:models}
\end{table}
It is also relevant to distinguish whether the influence of surface tension/conservative Allen--Cahn regularization is included in the closure terms themselves or in the computation of the eddy-viscosity. For instance, for the classical Smagorinsky model employed in this work, while the eddy-viscosity is computed by balancing turbulent kinetic energy production and dissipation without including the effect of surface tension, it still includes a closure for subgrid scale surface tension modeled as in equation \ref{eq:tausurf2}. In a similar way, although the conservative Allen--Cahn terms are not included in the computation of the eddy-viscosity of both the Smagorinsky and SS models, the Allen--Cahn terms are included in the set of equations (see the inclusion of the Allen--Cahn terms in equation \eqref{eq:tauphiu2}). Applying the SS or Smagorinsky models directly within the CDI framework would therefore be inconsistent. Both models are derived for VOF, where no regularization terms appear, so using them here means applying them blindly to a set of equations they were not designed for. In the CDI framework, the conservative Allen--Cahn terms are active in the phase-field equation and unavoidably contribute to the subgrid-scale interfacial dynamics, so their effect has to be accounted for in the eddy-viscosity as well. We therefore extend the SS model to the CDI framework: surface tension enters both the eddy-viscosity and the SGS closure in the momentum equation, and the Allen--Cahn terms enter the eddy-viscosity through their contribution to the phase-field equation, so that the regularization terms become part of the modeling choices.

\section{Computational approach}
\label{sec:comp_approach}
We use the same spatial and temporal discretization schemes and solver for all DNS and LES calculations throughout this work. We use a fourth-order Runge-Kutta (RK4) explicit scheme for time stepping. In space, we use a second-order central finite difference discretization on a standard uniform staggered Cartesian grid, in which velocity components and all fluxes are stored on their respective cell faces, while pressure, density, viscosity, the phase field variable, and all concentration fields are stored at cell centers. The implementation is three-dimensional and parallelized using MPI. Further details about the discretization schemes, including pseudo-algorithms, can be found in~\cite{mirjalili2021consistent,mirjalili2024conservative}.

\section{Numerical results}\label{sec:results}
In this section, we present numerical results for the models described in Section \ref{sec:models_summary}, organized as follows. While the governing equations and the associated closures have been defined in the previous sections, the appropriate choice of filtering technique which is suitable for diffuse-interface approaches is non-trivial. In the first subsection, consequently, we consider a simplified one-dimensional setting, where the interfacial profiles are defined analytically, to determine the appropriate Gaussian filter which can be used to approximate a coarse analytical profile with a filtered version of a more refined profile. Second, once the filter used as reference has been chosen, we proceed with a-priori analyses of droplets in homogeneous isotropic turbulence with a specific focus on the additional terms associated with the conservative Allen--Cahn regularization. Finally, based on these analyses, we will comprehensively test the proposed model in a-posteriori LES. 

\subsection{The implicit filtering operation associated with diffuse interface approaches}
The classical rationale behind the LES formulation starts by assuming there exists a certain filtering procedure which distinguishes small-scale dynamics, which can be considered universal and easy to approximate, from the large-scale motions of the flow field which are instead case dependent. In practice, such a filter is assumed to be proportional to the computational grid size. Within the framework of LES of two-phase flows using the diffuse-interface approach, it is worth asking which filter is more suitable for this specific problem. The conservative Allen--Cahn formulation is designed so that a straightforward definition of a coarse representation of an interface in equilibrium has an analytical expression which coincides with a hyperbolic tangent profile. In particular, it is known that for a one-dimensional interface, given by
\begin{equation}
\phi(x) = \frac{1}{2} \bigg(1 -\mathrm{tanh} \bigg ( \frac{x-x_{I}}{2\epsilon}\bigg) \bigg) 
\label{eqn:tanh}
\end{equation}
the conservative Allen--Cahn terms are perfectly balanced, a condition denoted as phase-field equilibrium, such that 
\begin{equation}
\epsilon \frac{\partial \phi}{\partial x_{i}} -\phi(1-\phi)n_{i} = 0.
\label{eq:eq}
\end{equation}
Supposing the dynamics of the interface is well resolved both in terms of advection (DNS or laminar flows) and of surface tension (low Weber numbers), equation \eqref{eq:eq} is mostly fulfilled and the interfacial profile can be often considered in equilibrium. However, in under-resolved configurations it is expected that due to either spatial under-resolution of turbulence (like in LES) or in proximity of break-up events, the interfacial profile might be significantly out of equilibrium, leading to non negligible influence on the overall dynamics. It is then worth investigating how these terms behave when the filtering operation commonly used in LES is introduced. 

If equation \eqref{eq:eq} is known to be exact for the phase field at equilibrium which has an analytical hyperbolic tangent profile (equation \eqref{eqn:tanh}), after filtering with a coarsening factor $m$, the question to be addressed is the following: for a filtered phase field $\overline{\phi}^m$, where $m$ denotes the coarsening factor, is it true that $m \epsilon\frac{\partial \overline{\phi}}{\partial x_{i}} -\overline{\phi}(1-\overline{\phi})\widehat{n}_{i} =0$?

To investigate this question precisely, we consider the following functions in order to have a periodic profile:
\begin{align}
  \phi_{eqbm}(x) &= \frac{1}{2}\left[
      \tanh\!\left(\frac{x+\pi/2}{2\Delta}\right)
    - \tanh\!\left(\frac{x-\pi/2}{2\Delta}\right)\right], \label{eq:phi_eqbm1}\\[4pt]
  \phi^{m}_{eqbm}(x) &= \frac{1}{2}\left[
      \tanh\!\left(\frac{x+\pi/2}{2m\Delta}\right)
    - \tanh\!\left(\frac{x-\pi/2}{2m\Delta}\right)\right], \label{eq:phi_eqbm2}
\end{align}
with $x \in [-\pi,\pi]$. Each expression describes a slab of fluid with $\phi=1$ in $|x|<\pi/2$ surrounded by another fluid with $\phi=0$, with two interfaces at $x=\pm\pi/2$ and thickness $\Delta$ (respectively $m\Delta$). Its three-dimensional extension, with the appropriate choice of $m$, is the same filter used to filter the DNS dataset.

Employing these expressions instead of a single hyperbolic tangent profile is just to simplify the treatment of boundaries in the filtering operation and to be more consistent with the final application (\ie, droplets in HIT) where tri-periodic boundary conditions are enforced.

The filtered phase field is obtained by applying a Gaussian filter with periodic boundary conditions,
\begin{equation}
    \overline{\phi}^{m}(x) = \int_{-\pi}^{\pi} G_\ell (x-\xi)\phi(\xi)\,d\xi,
\end{equation}
where
\begin{equation}
    G_\ell(r)=\sum_{k=-\infty}^{+\infty}\frac{1}{\sqrt{2\pi}\sigma_x}\exp\left[-\frac{(r+2\pi k)^2}{2\sigma_x^2}\right], \qquad \sigma_x = \frac{\ell}{2\sqrt{3}},
\end{equation}
and the filter width is defined as
\begin{equation}
    \ell = m\Delta.
\end{equation}

It is relevant to point out that after filtering with an optimal filter which probably will differ from the nominal one, the Allen--Cahn terms should be evaluated as 
\begin{equation}
\overline{\epsilon}\frac{\partial \overline{\phi}}{\partial x_{i}} -\overline{\phi}(1-\overline{\phi})\widehat{n}_{i},
\end{equation}
with $\overline{\epsilon}=\overline{\Delta}=m\Delta$. In other words, we can consider a different filter width $m$ for the phase field but the value of $\overline{\epsilon}$ is necessarily linked to the nominal coarsening of the grid.

Our objective is to identify the optimal value $m^*$ such that $\overline{\phi}^{m^*}(x)$ provides the best approximation of $\phi_{eqbm}^{m}(x)$. This can be formulated as the following optimization problem:
\begin{equation}
    m^* = \underset{m}{\operatorname{arg\,min}}\,
    \left\| \overline{\phi}^m - \phi_{eqbm}^m \right\|.
\end{equation}
Alternatively, the optimal value $m^*$ can be determined by minimizing the difference between the corresponding Allen--Cahn residuals, namely
\begin{equation}
    m^* = \underset{m}{\operatorname{arg\,min}}\,
    \left\| AC(\overline{\phi}^m) - AC(\phi_{eqbm}^m) \right\|,
\end{equation}
where
\begin{equation}
    AC(\phi) = \frac{\partial}{\partial x_j} \left[ \Gamma \left( \epsilon \frac{\partial \phi}{\partial x_j}- \phi(1-\phi)n_j \right)\right].
\end{equation}
Both optimization criteria yield the same optimal value $m^*$. Therefore, since the residual-based criterion does not provide any additional information, the corresponding results are not
reported here.

\begin{figure}[h!]
\centering
\includegraphics[width=0.9\textwidth]{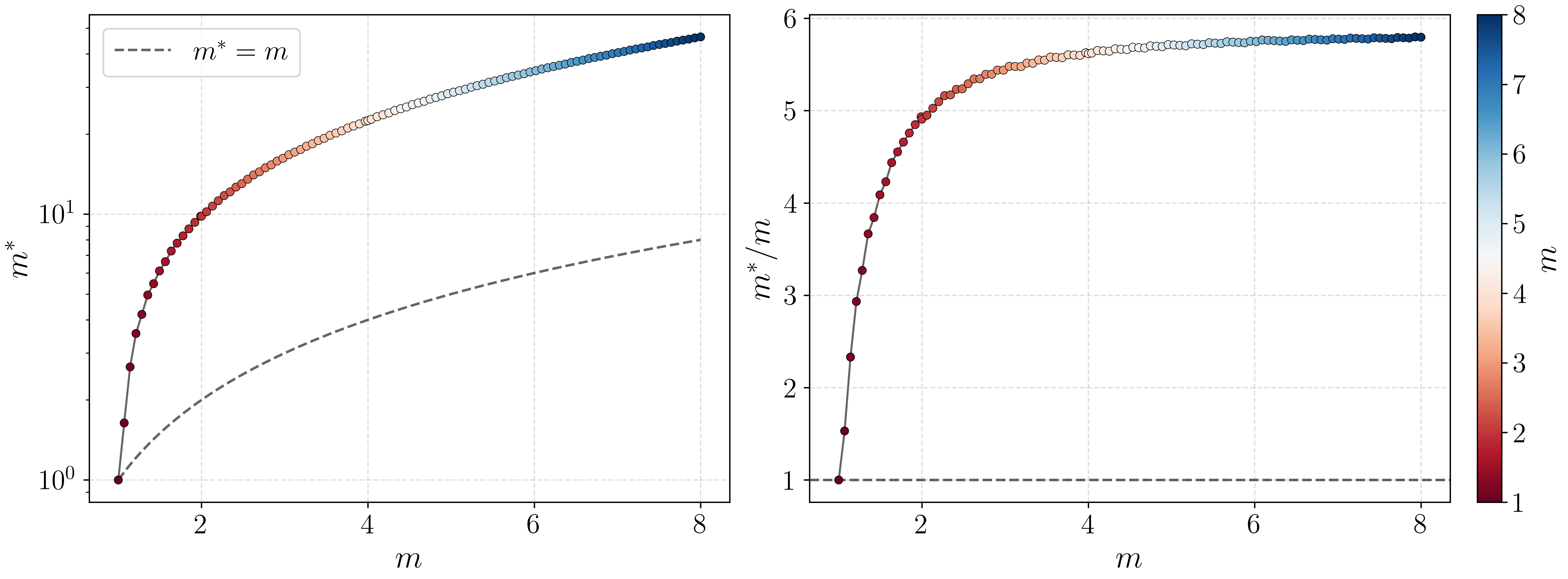}
\caption{Optimized value $m^{*}$ as a function of the analytical value of the coarsening factor $m$ (left) and ratio between them (right). The dashed gray line denotes the expected scaling $m^{*}=m$.}
\label{fig:phi1D_0}
\end{figure}

We varied $m$ in the range $[1,8]$ and sought the optimal $m^{*}$ so that $\overline{\phi}^{m^{*}}(x) \approx \phi_{eqbm}^{m}(x)$. Since the problem is low dimensional and simple to solve, we simply sampled a large number of values of $m^{*}$ and retained the one with minimal distance between $\overline{\phi}^{m^{*}}(x)$ and  $\phi_{eqbm}^{m}(x)$. The results of such an optimization are shown in figure \ref{fig:phi1D_0}.
In order for the filtered phase field to be comparable with the analytical expression based on the hyperbolic tangent formula, the values of $m^{*}$ need to be significantly larger than the expected ratio $m$. We can also observe that the scaling is very similar after the first few values of $m$. For example, as used later on, for an expected filter width of $m=2$ we actually need to filter $m^{*} \approx 10$ in order for the phase fields to be comparable. Along these lines, on the right panel of figure \ref{fig:phi1D_0} we show the ratio between $m^{*}$ and $m$. For sufficiently large coarsening factors, the ratio between these two quantities saturates between $5$ and $6$, meaning that the optimal filter is approximately five to six times larger than the expected one.

\begin{figure}[h!]
\centering
\includegraphics[width=0.99\textwidth]{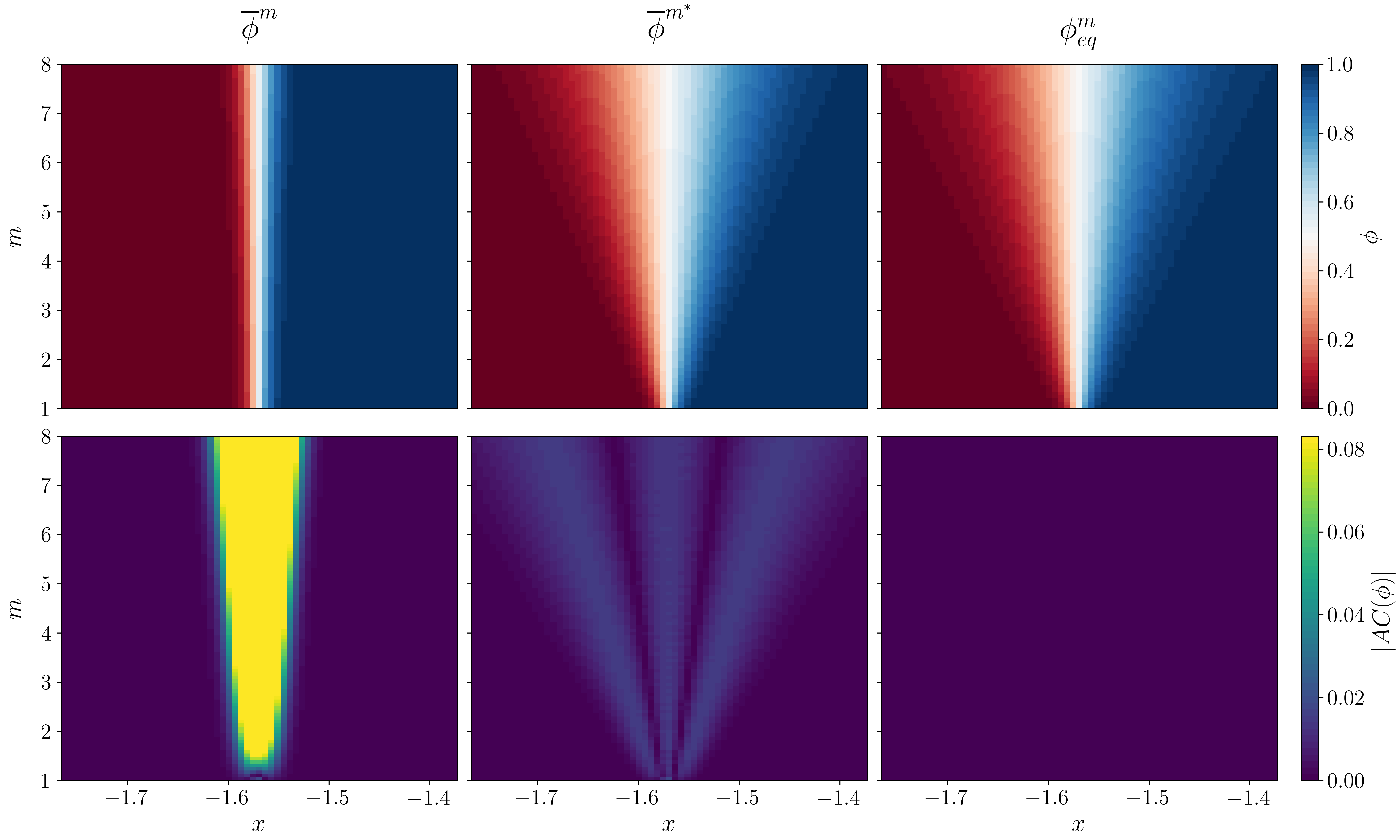}
\caption{First row: comparison of phase fields obtained via nominal filtering $\overline{\phi}^{m}(x)$ (left), optimal filtering $\overline{\phi}^{m^{*}}(x)$ (center), and analytical equilibrium profile $\phi_{eqbm}^{m}(x)$ (right), shown for different values of the nominal filter width ratio $m$. Second row: corresponding Allen--Cahn terms evaluated from the nominally filtered field (left), optimally filtered field (center), and analytical coarse-grained field (right), for the same range of filter width ratios $m$. The view is limited to the vicinity of the left interface at $x=-\pi/2$.}
\label{fig:phi1D}
\end{figure}

In figure \ref{fig:phi1D}, instead, from left to right, we show the filtered phase field with $m^{*}=m$, the result of the optimization and the equilibrium profile. Secondly, we show the corresponding conservative Allen--Cahn terms associated with each phase field representation as additional error metric. In this figure we show a localized view of the profile introduced in equations \eqref{eq:phi_eqbm1}-\eqref{eq:phi_eqbm2} as we are interested in the behavior of the phase field only in very close proximity of the interface.

\begin{figure}[h!]
\centering
\includegraphics[width=0.99\textwidth]{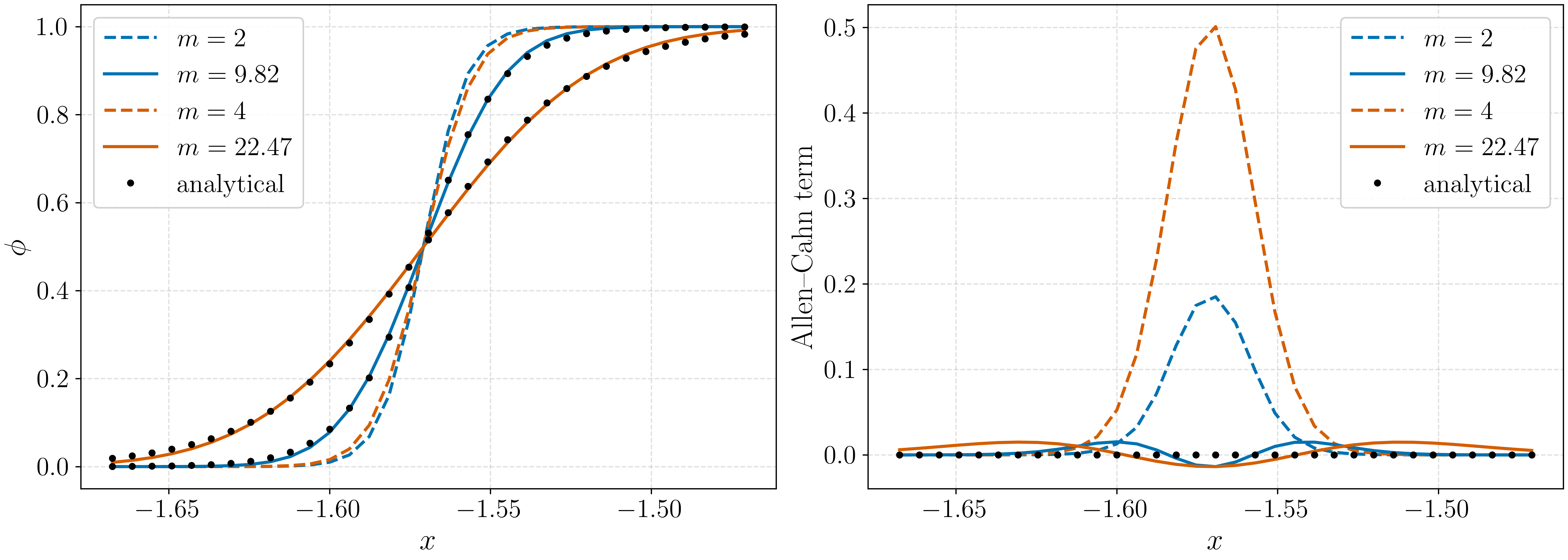}
\caption{Zoomed view of hyperbolic tangent profiles (left) and corresponding conservative Allen--Cahn term (right) for two different nominal coarsening factors $m=2$ and $m=4$. Solid lines indicate the filtered phase field based on the optimized filter width $m^{*}$ (\ie, $\overline{\phi}^{m^*}$), dashed lines indicate the nominal filtered phase field (\ie, $\overline{\phi}^{m}$), whereas symbols indicate the expected analytical profile.}
\label{fig:phi1D_2}
\end{figure}

First, we can clearly observe how the nominally filtered phase field is much less diffuse than the analytical expression of the equilibrium profile. The nominal Gaussian filter with characteristic length scale $m\Delta$ is not an appropriate definition as it filters only very little of the initial profile.
In figure \ref{fig:phi1D_2} we compare the cases $m=2$ and $m=4$ to ease the visualization. In this figure, we can clearly notice the good agreement between the optimally filtered phase field $\overline{\phi}^{m^*}$ and the expected coarse-grained hyperbolic tangent profile $\phi_{eqbm}^{m}$. At the same time, we can also observe the significant differences between the standard nominal filter based on $m$ (\ie, $\overline{\phi}^{m}$) and the equilibrium hyperbolic tangent profile. Finally, we can also notice in the right panel how these differences are reflected in the computation of the conservative Allen--Cahn term: the standard choice of filtering causes these terms to not be balanced and significant non-zero values are observed. Instead, by finding the optimal filter we are also able to minimize the errors in terms of the Allen--Cahn terms.
The values of optimized filters will be used in the subsequent sections as relevant reference for quantities involving the filtered phase field (\eg, the total interfacial area).

\subsection{The computational DNS dataset}
To generate the data for this work, we perform two-phase DNS calculations of drops in decaying Homogeneous Isotropic Turbulence  with $\mathrm{Re}_{\lambda} \approx 36$ which leads to an eddy-turnover time of $\tau_{e}=0.386103$s. We use an in-house two-phase flow solver based on the conservative Allen--Cahn phase field method~\cite{mirjalili2020conservative,mirjalili2021consistent}. We use $\rho_{1}=\rho_{2}=5$, $\mu_{1}=\mu_{2}=0.005$ and $\sigma=0.025$. The dimensionless numbers characterizing the flows are the Weber number ($\mathrm{We}=\rho_{1}V^{2}d/\sigma$), the Ohnesorge number ($\mathrm{Oh}=\mu_{1}/\sqrt{\rho_1 \sigma d}$) where $d$ is the effective diameter of the drop, and $V$ is the velocity scale of the flow (RMS velocity at $t=0$). In all simulations, the Ohnesorge number is small, corresponding to small viscous effects, and the Weber number from the drop breakup spans $\mathcal{O}(0.1)$--$\mathcal{O}(100)$, resulting in a variety of outcomes in terms of drop breakup. Unit density and viscosity ratios make the study relevant to emulsions while enabling faster computations and simpler analysis by reducing the number of dimensionless numbers. At the same time, this simplified setting allows for a smaller number of unclosed SGS terms, which ultimately leads to a more targeted analysis focused on the diffuse interface approach and surface tension closure. Also, notice that the unit density ratio makes the present analysis hold for both Reynolds- and Favre-filtering. The domain is $1 \times 1 \times 1$, and periodic boundary conditions are applied for all three dimensions. All DNS calculations are performed on $256^{3}$ uniform staggered Cartesian grids.

\begin{figure}[h!]
\centering
\subfigure{\includegraphics[width=0.31\textwidth]{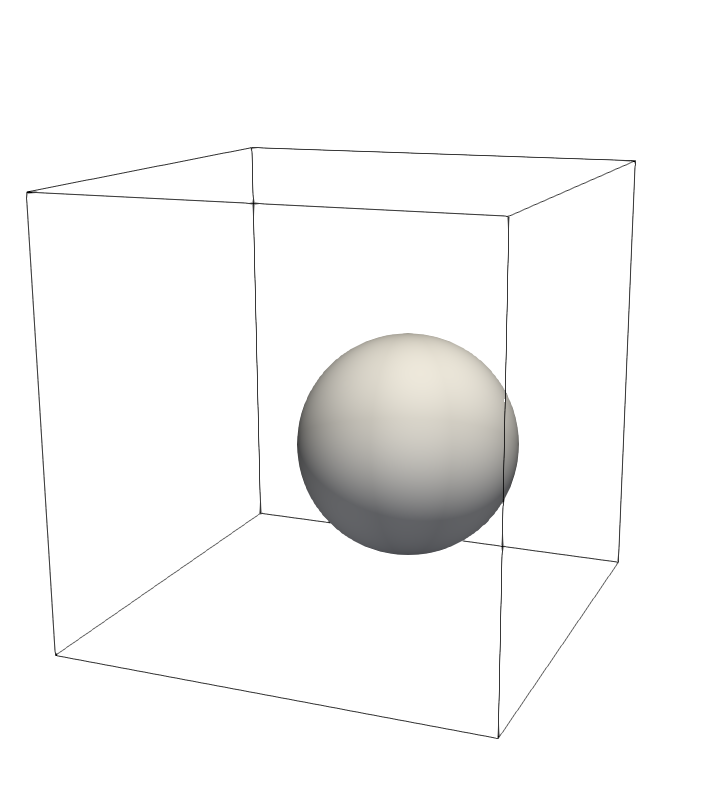}}
\subfigure{\includegraphics[width=0.31\textwidth]{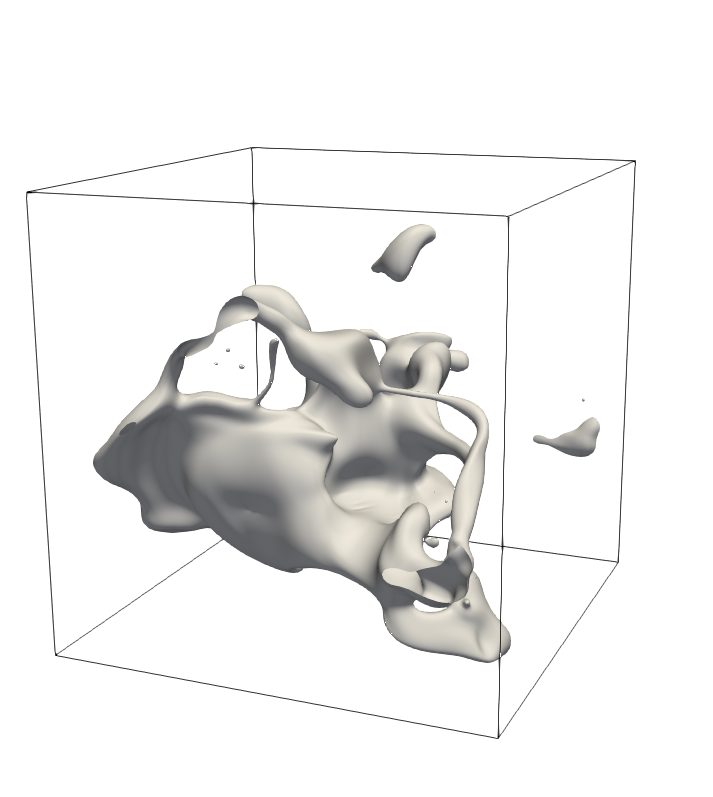}}
\subfigure{\includegraphics[width=0.31\textwidth]{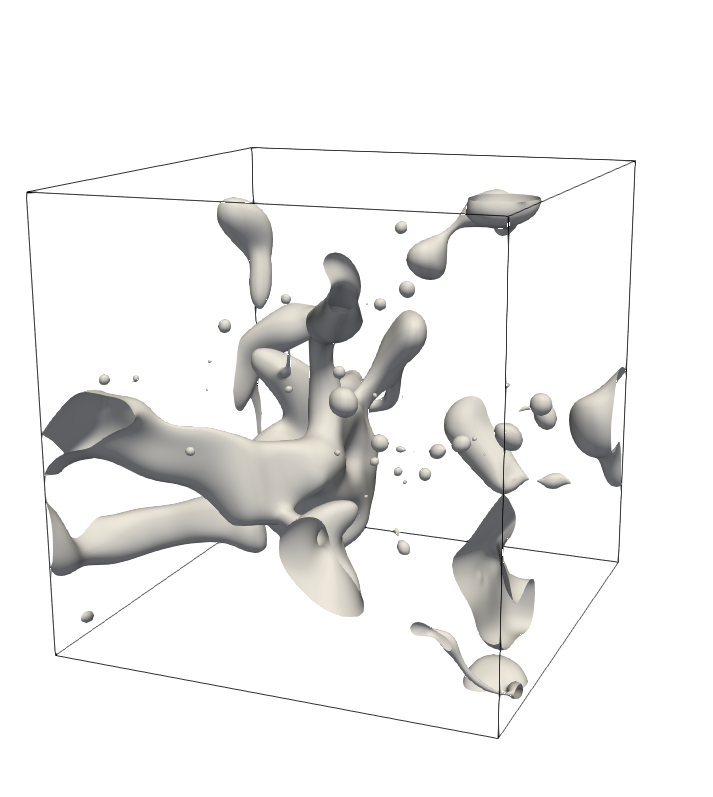}}
\subfigure{\includegraphics[width=0.31\textwidth]{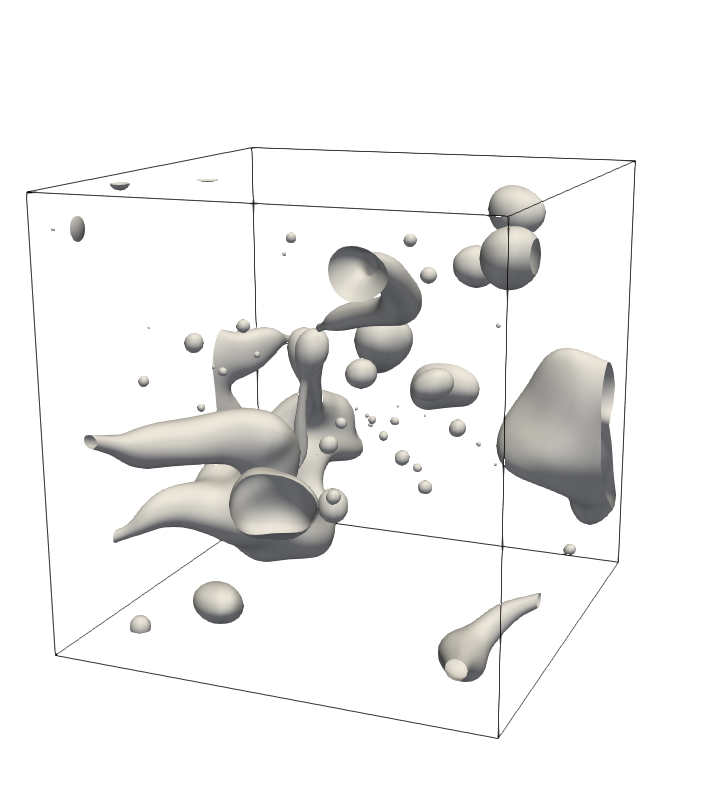}}
\subfigure{\includegraphics[width=0.31\textwidth]{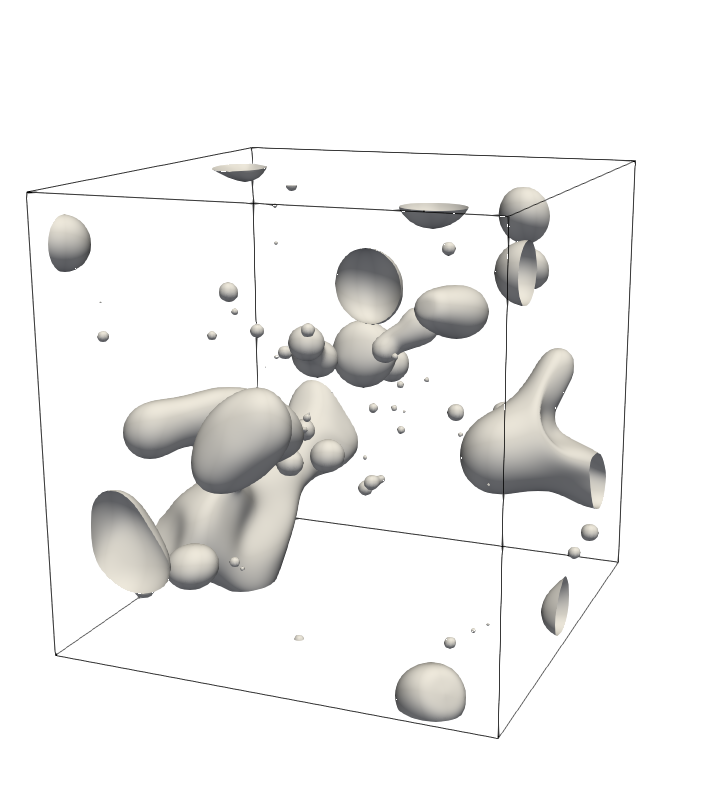}}
\subfigure{\includegraphics[width=0.31\textwidth]{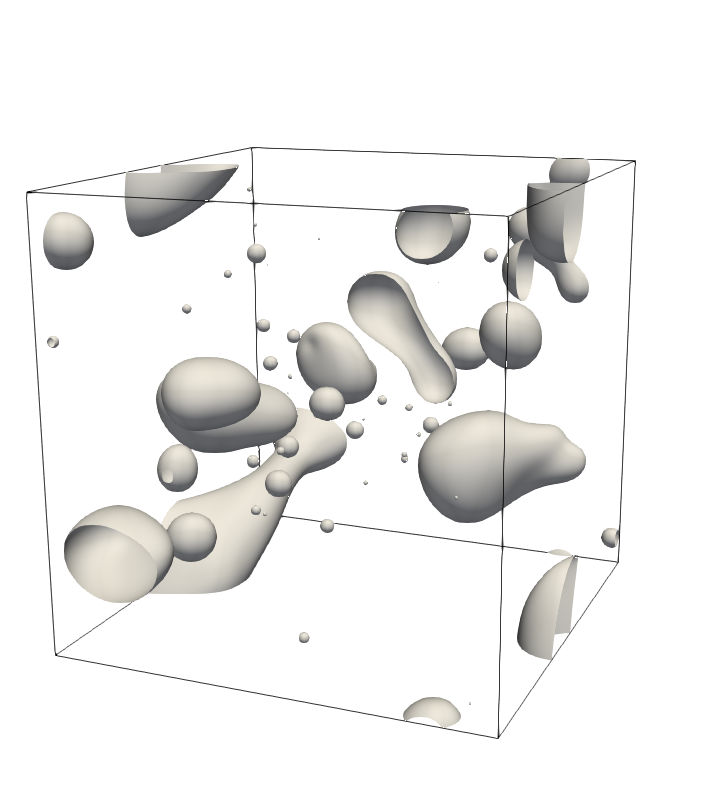}}
\caption{Example of evolution in time (every $\Delta t \approx 0.64 \tau_{e}$) for a two-phase drop in decaying HIT for the present DNS dataset. Time evolves from left to right, top to bottom.}
\label{fig:ex_dns}
\end{figure}

The velocity field is initialized by first running a single phase ($\phi=0$ everywhere) forced HIT DNS for $\Delta t=2$ using the linear forcing~\cite{lundgren2003linearly,rosales2005linear} of $F_{i}=B \rho u_{i}$ (with $B=0.3$) added to the right-hand side of the momentum equation. We then turn off the forcing and insert the drops. To gather sufficient statistics, we randomize the initial drop geometry and location. Note that because of the unit density and viscosity ratio, the drop placement only perturbs the momentum equation by replacing the linear forcing for turbulence with surface tension forces, resulting in stable two-phase calculations. Overall, the setup and parameters for these simulations are very similar to \cite{cundy2024physics}. Two-phase simulations of ten different initialized drops in decaying HIT are performed to the final time of $t_{final} \approx 16 \tau_{e}$.  As an example, figure \ref{fig:ex_dns} depicts the evolution of the system in time for one case in the HIT dataset for $\mathrm{We} \approx 150$.

\subsection{A-priori analysis}\label{sec:apriori}
As we are interested in the role played by the conservative Allen--Cahn terms within the framework of Large-Eddy Simulations of two-phase flows, we investigate the statistical behavior, a-priori, of such terms in a filtered sense. In particular, as a starting step, we consider the phase field equation in the continuum setting:
\begin{equation}
      \frac{\partial \phi}{\partial t} + \frac{\partial u_{j} \phi}{\partial x_{j}} =\frac{\partial}{\partial x_{j}} \bigg( \Gamma \bigg( \epsilon \frac{\partial \phi}{\partial x_{j}} - \phi(1-\phi) n_{j} \bigg) \bigg).
      \label{eq:cdi2}
\end{equation}
Upon filtering, we obtain
\begin{align}
      \frac{\partial \overline{\phi}}{\partial t} + \frac{\partial \tilde{u}_{j} \overline{\phi}}{\partial x_{j}} & =\overline{\frac{\partial}{\partial x_{j}} \bigg( \Gamma \bigg( \epsilon \frac{\partial \phi}{\partial x_{j}} - \phi(1-\phi) n_{j} \bigg)\bigg)} + \frac{\partial}{\partial x_{j}}\bigg(\widetilde{u}_{j} \overline{\phi}-\overline{u_{j}\phi}\bigg) \notag \\ & = \overline{\frac{\partial}{\partial x_{j}} \bigg( \Gamma \bigg( \epsilon \frac{\partial \phi}{\partial x_{j}} - \phi(1-\phi) n_{j} \bigg)\bigg)} + \tau^{\phi u}.
      \label{eq:cdi3}
\end{align}
Notice that as the filtered velocity field is itself divergence free due to the unit density ratio, writing the advective term of the unclosed term $\tau^{\phi u}$ in conservative or non-conservative form is equivalent on the continuum level.

At first, we are interested in assessing the relevance of the filtered conservative Allen--Cahn term in comparison with the unclosed contribution arising from the advective term. Namely, we are interested in comparing the first and second terms on the right-hand side of equation \eqref{eq:cdi3}.
\begin{figure}[h!]
\centering
\includegraphics[width=0.95\textwidth]{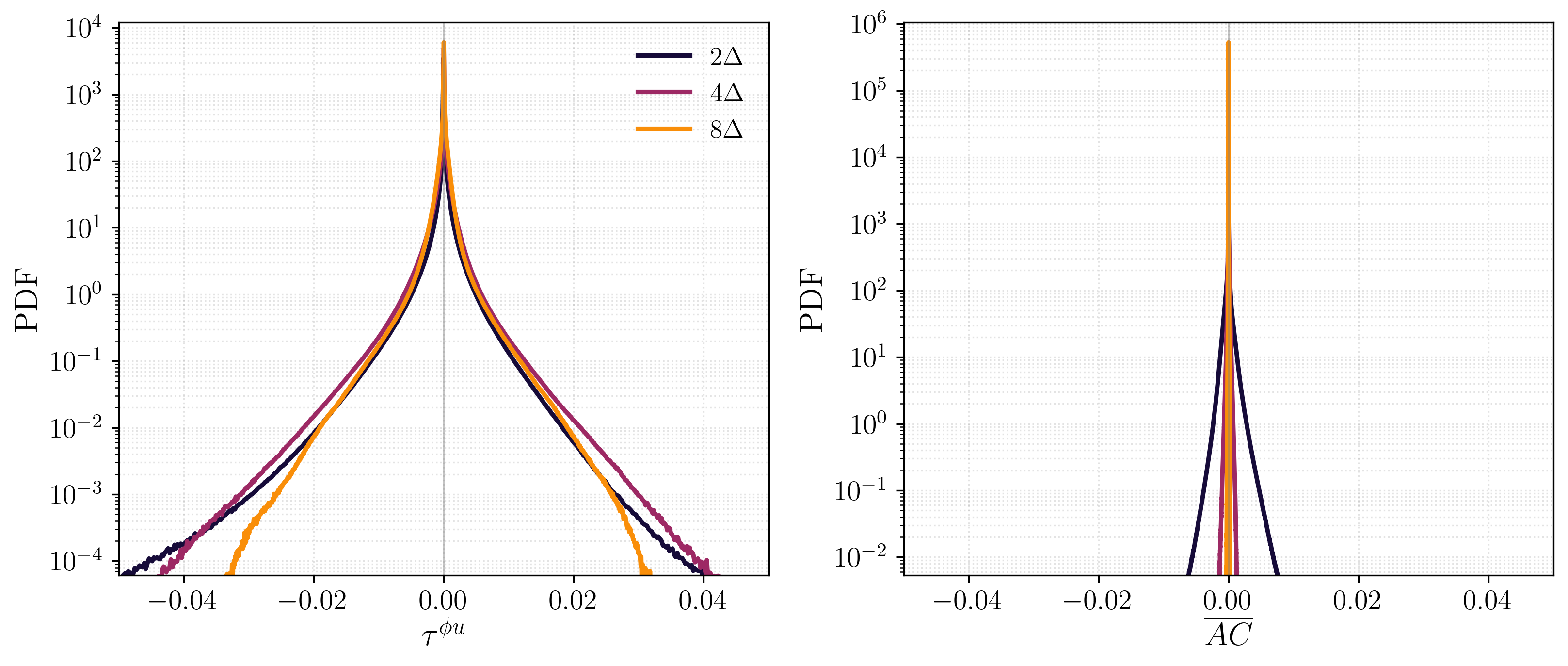}
\caption{Probability Density Functions of the unclosed term $\tau^{\phi u}$ and of the filtered conservative Allen--Cahn terms for filter width equal to $2,4$ and $8$ times the DNS grid spacing.}
\label{fig:pdfs}
\end{figure}
In figure \ref{fig:pdfs} we show the probability density functions across the full dataset of the unclosed term $\tau^{\phi u}$ and of the filtered conservative Allen--Cahn terms for filter width equal to $2,4$ and $8$ times the DNS grid spacing. We can observe how the unclosed term $\tau^{\phi u}$, for varying filtering widths, is still significantly different from zero, indicating a persisting need for modeling of such a term. The filtered conservative Allen--Cahn terms, instead, are significantly smaller and they get even less relevant as the filter width increases. This is reasonable for two main reasons. First, at DNS resolution, the interfacial dynamics are expected to be well resolved, and the conservative Allen–Cahn terms can, in many cases, be considered close to equilibrium and therefore approximately zero. Second, when the filter width is sufficiently large, filtering a sharp interface or a diffuse interface with a sufficiently small thickness yields very similar results.

It is then reasonable to assume that the relevant governing equation for coarse grained phase field would be:
\begin{equation}
      \frac{\partial \overline{\phi}}{\partial t} + \frac{\partial \tilde{u}_{j} \overline{\phi}}{\partial x_{j}} = \tau^{\phi u },
      \label{eq:cdi4}
\end{equation}
which is exactly the same equation classically considered for LES of two-phase flows (compare with equation \ref{eq:vof}). Also, as the cases herein considered involve unit density ratios, the divergence of the filtered field is indeed equal to zero and writing the above equation in conservative and non-conservative form is equivalent in the continuum sense.

Although these are the equations considered in sharp interface approaches such as VOF, due to the intrinsic nature of the numerical resolution of the fully coupled system, in order to retain stability and accurate description of the interface dynamics, including a non-smeared finite interface thickness, we require the addition of the conservative Allen--Cahn terms computed with the filtered phase field. Using equation \eqref{eq:tauphiu2} the governing equation for the filtered phase field becomes:
\begin{equation}
      \frac{\partial \overline{\phi}}{\partial t} + \frac{\partial \tilde{u}_{j} \overline{\phi}}{\partial x_{j}} = \frac{\nu_{t}}{\mathrm{Sc}_{t}} \frac{\partial^{2} \overline{\phi}}{\partial x_{j} \partial x_{j}} + \frac{\partial}{\partial x_{j}} \bigg( \Gamma \bigg( \epsilon \frac{\partial \overline{\phi}}{\partial x_{j}} - \overline{\phi}(1-\overline{\phi}) \widehat{n}_{j} \bigg)\bigg).
      \label{eq:cdi5}
\end{equation}
Notice that the above equation will be shared among all the models considered in this work. The key difference will be if the approximation of equation \eqref{eq:tauphiu2} is included or not in the computation of the eddy-viscosity.

In the a-priori setting we are then interested in investigating the interplay between the unclosed term $\tau^{\phi u}$ and its approximation defined in equation \eqref{eq:tauphiu2}.

\begin{figure}[h!]
\centering
\includegraphics[width=0.95\textwidth]{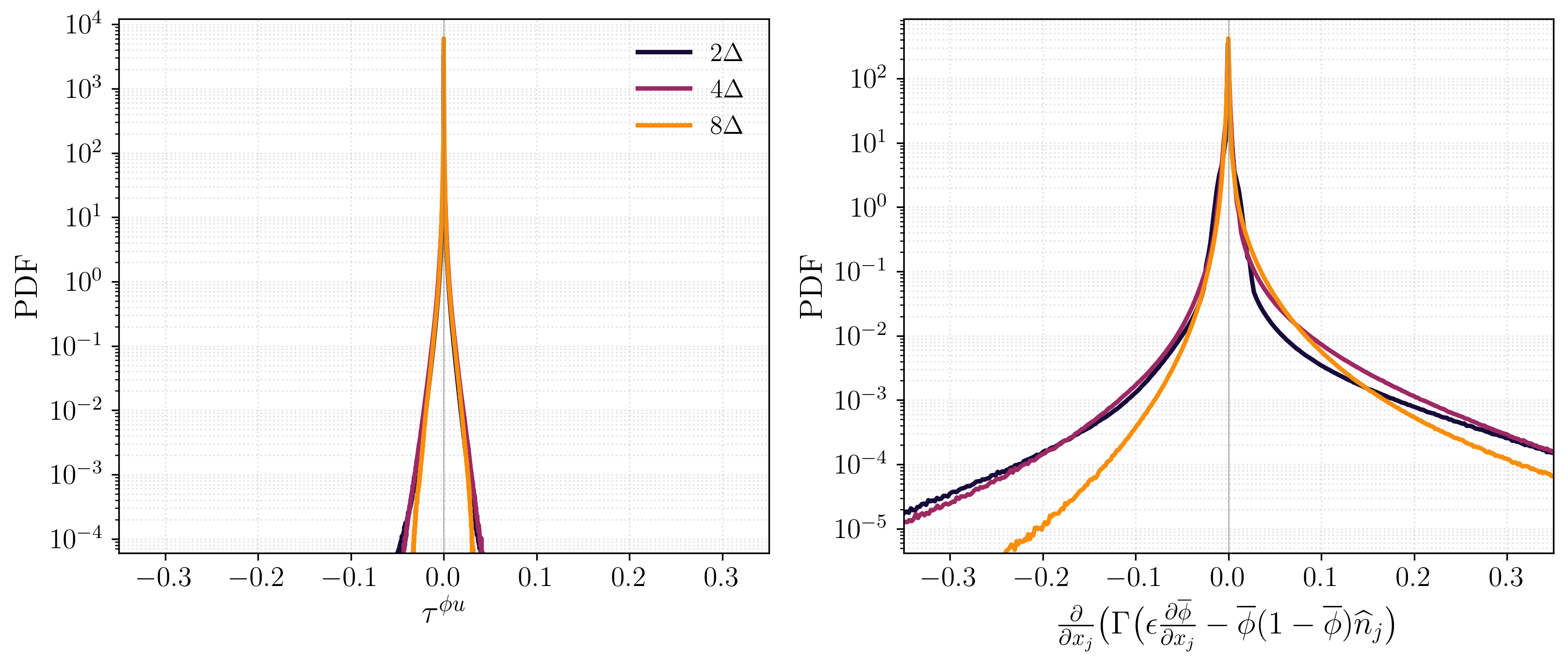}
\caption{Probability Density Functions of the unclosed term $\tau^{\phi u}$ and of the conservative Allen--Cahn terms computed with the filtered phase field $\overline{\phi}$ for filter width equal to $2,4$ and $8$ times the DNS grid spacing.}
\label{fig:pdfs2}
\end{figure}

In figure \ref{fig:pdfs2} we show the PDFs of $\tau^{\phi u}$ and of the conservative Allen--Cahn terms computed with the filtered phase field $\overline{\phi}$ for filter width equal to $2,4$ and $8$ times the DNS grid spacing.
We observe that their ranges are significantly different. It is worth highlighting, however, that the conservative Allen--Cahn terms are significantly different when computed a-priori and a-posteriori as they are very much intrinsically related to the current out-of-equilibrium state of the profile, which is considerably different in a-priori and a-posteriori settings. Based on the analyses related to the optimal filter for a diffuse interface, we would expect these terms to be significantly closer to zero if they were one-dimensional and close to the equilibrium condition.
\begin{figure}[h!]
\centering
\includegraphics[width=0.95\textwidth]{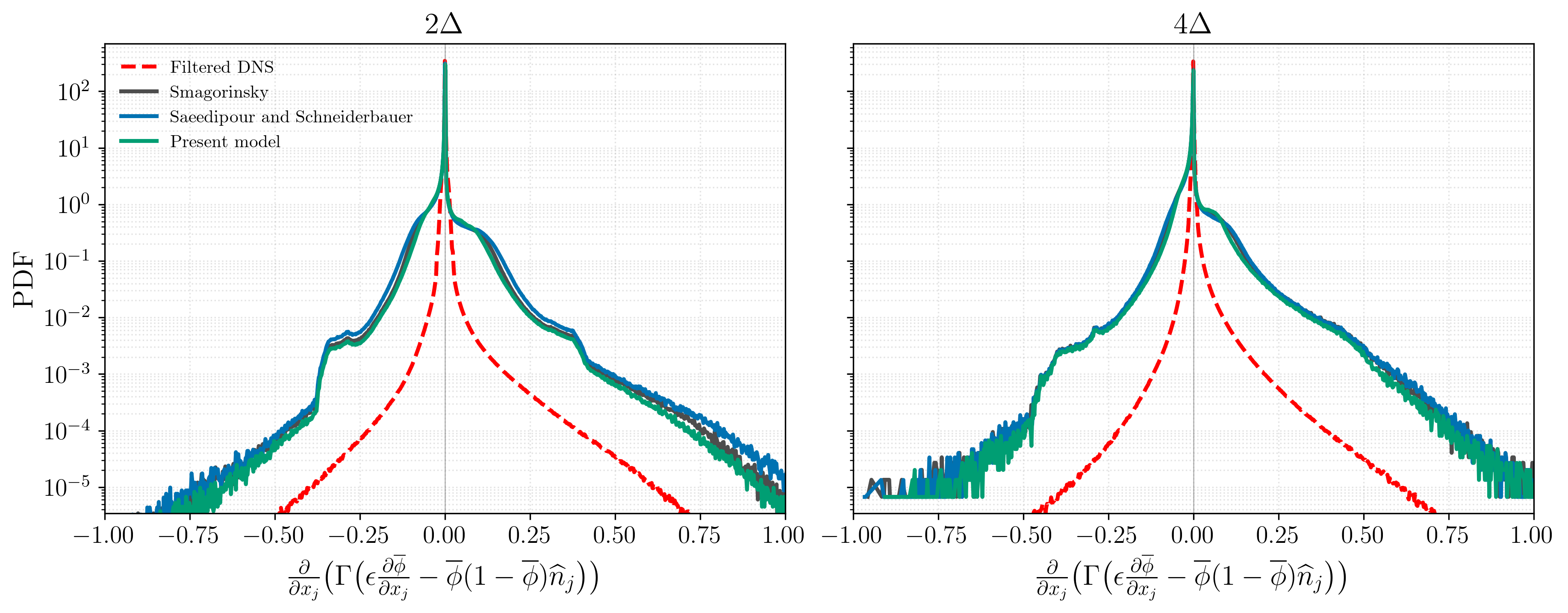}
\caption{Probability Density Functions of the conservative Allen--Cahn terms computed with the filtered phase field $\overline{\phi}$ from DNS and with phase field obtained from the corresponding LES. Left, filter width equal to $2\Delta$; right, filter width equal to $4\Delta$.}
\label{fig:pdfs3}
\end{figure}
Keeping this in mind, in figure \ref{fig:pdfs3} we compare the PDFs of the conservative Allen--Cahn terms in a-priori and a-posteriori sense. As expected, these terms behave significantly differently when computed in LES runs and after filtering of DNS data. In particular, we observe significantly larger probabilities throughout the whole range for a-posteriori runs, indicating that these terms are significantly more out of equilibrium in a-posteriori rather than a-priori.

It is important to emphasize that the conservative Allen–Cahn terms are essential in a-posteriori LES simulations to ensure the stability and accuracy of the numerical scheme. Accordingly, in the following sections, we will focus on how the eddy-viscosity computation can be modified to account for the presence of these terms. This can be interpreted as an additional constraint that the model must satisfy.

\subsection{A-posteriori analysis}\label{sec:aposteriori}
As discussed in the previous subsections, although the ranges of the unclosed terms in the phase-field equation and of the Allen--Cahn terms are significantly different in a-priori analyses, a distinct trend is expected to emerge from a-posteriori calculations. The conservative Allen--Cahn terms, in fact, are significantly closer to the equilibrium condition in well-resolved scenarios such as DNS. In under-resolved interfacial dynamics such as the one encountered in a-posteriori LES we expect significantly different impact of the conservative Allen--Cahn terms.

\begin{figure}[h!]
\centering
\subfigure{\includegraphics[width=0.31\textwidth]{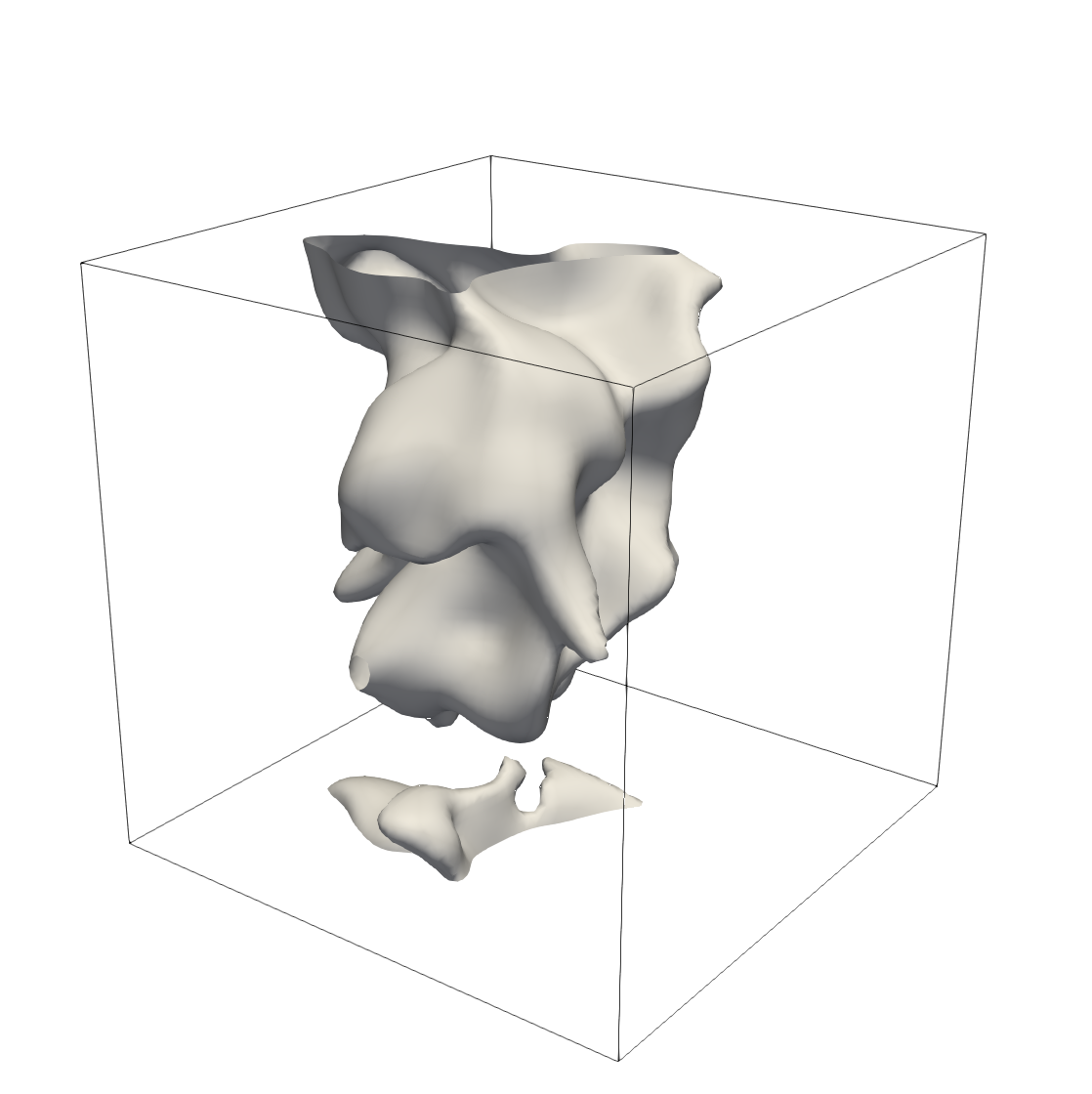}}
\subfigure{\includegraphics[width=0.31\textwidth]{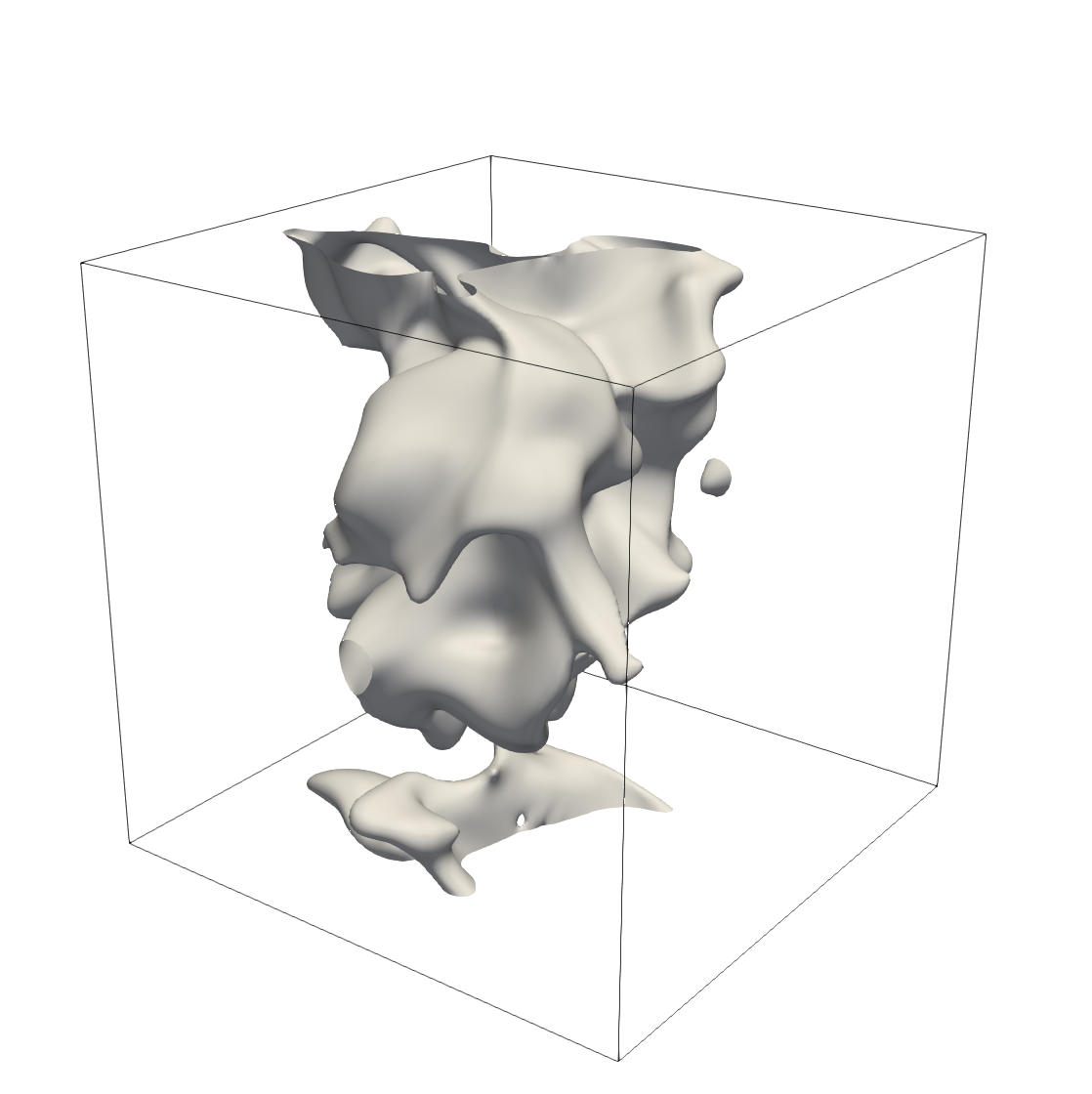}}
\subfigure{\includegraphics[width=0.31\textwidth]{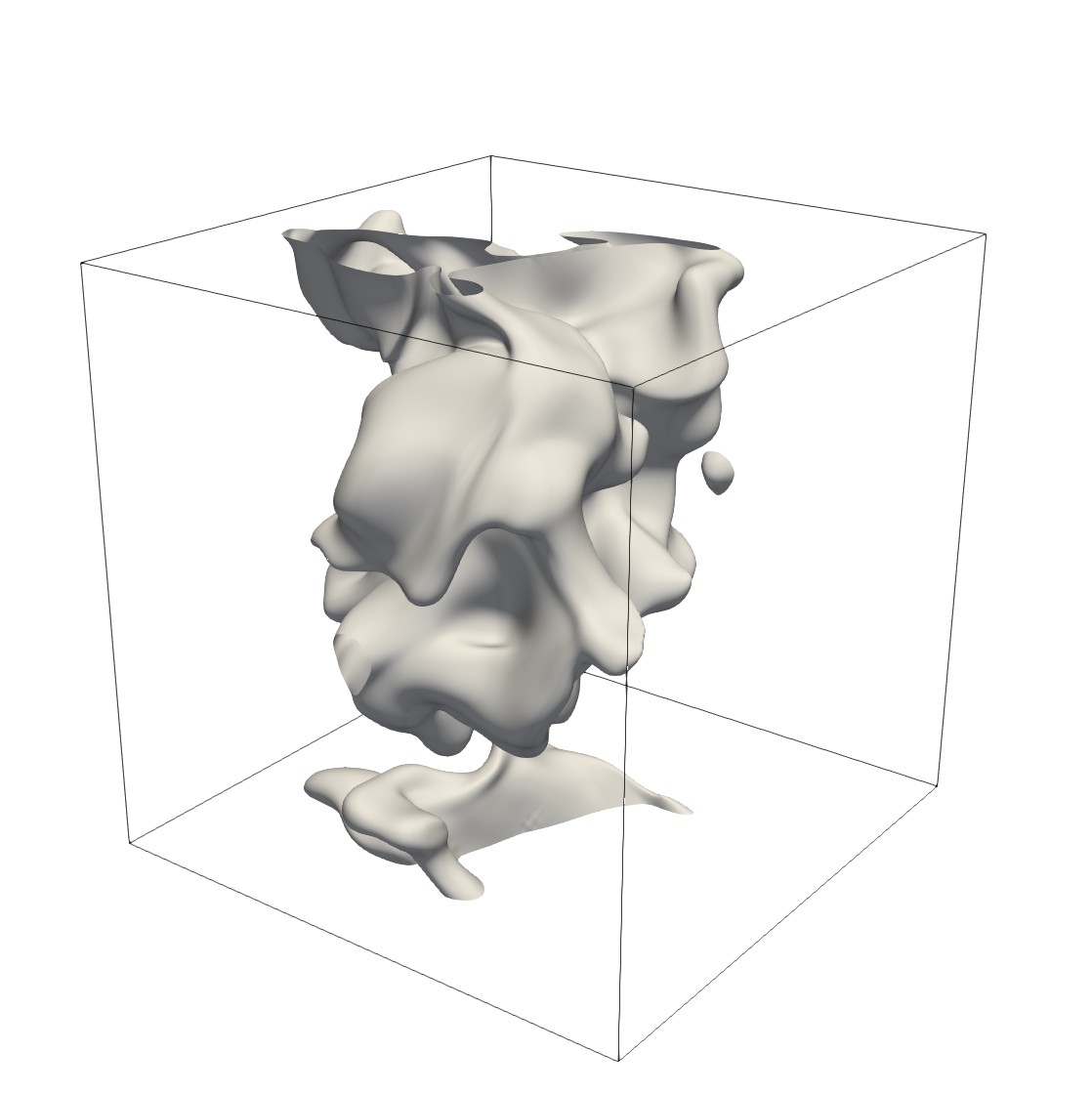}}
\subfigure{\includegraphics[width=0.31\textwidth]{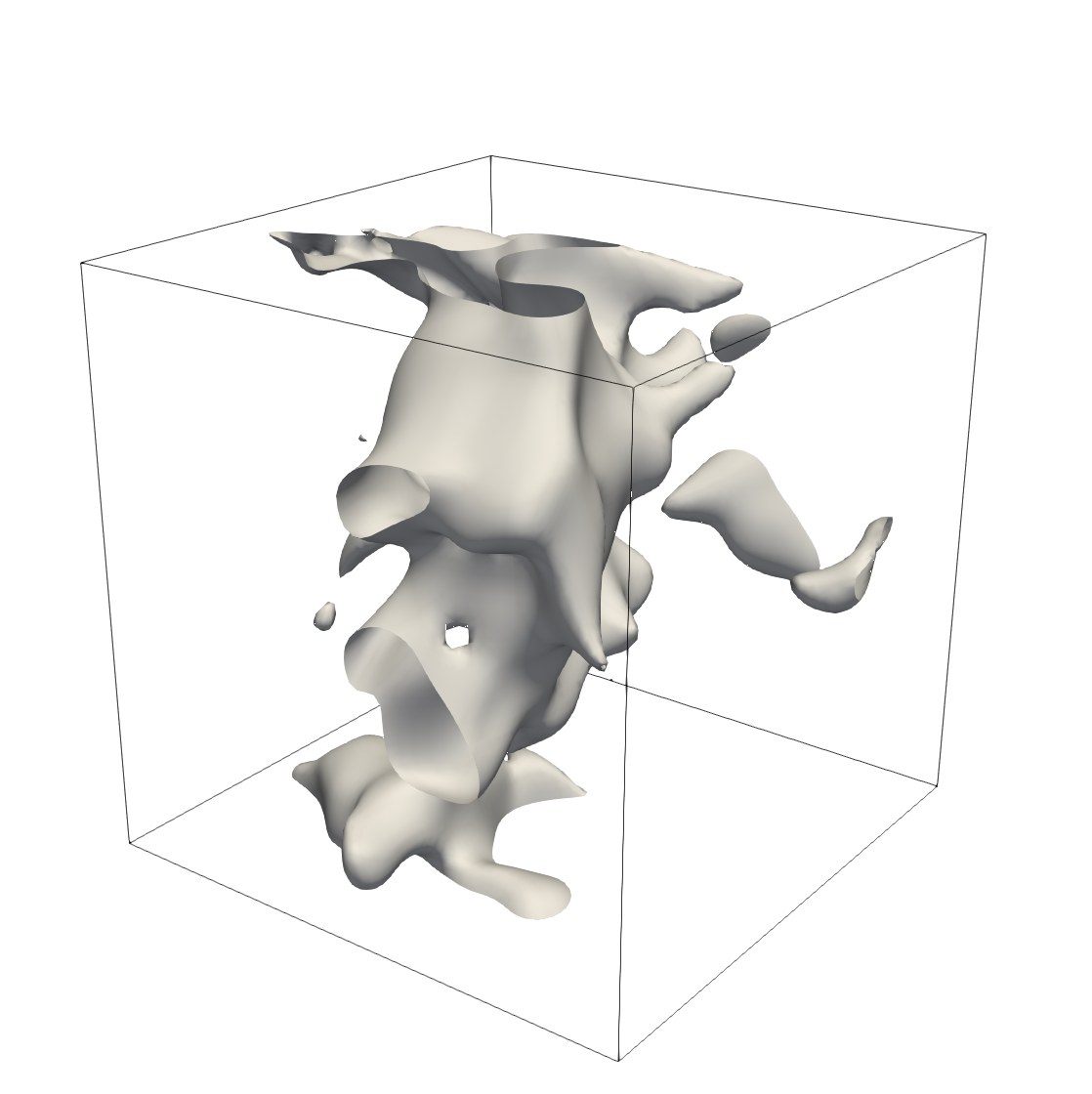}}
\subfigure{\includegraphics[width=0.31\textwidth]{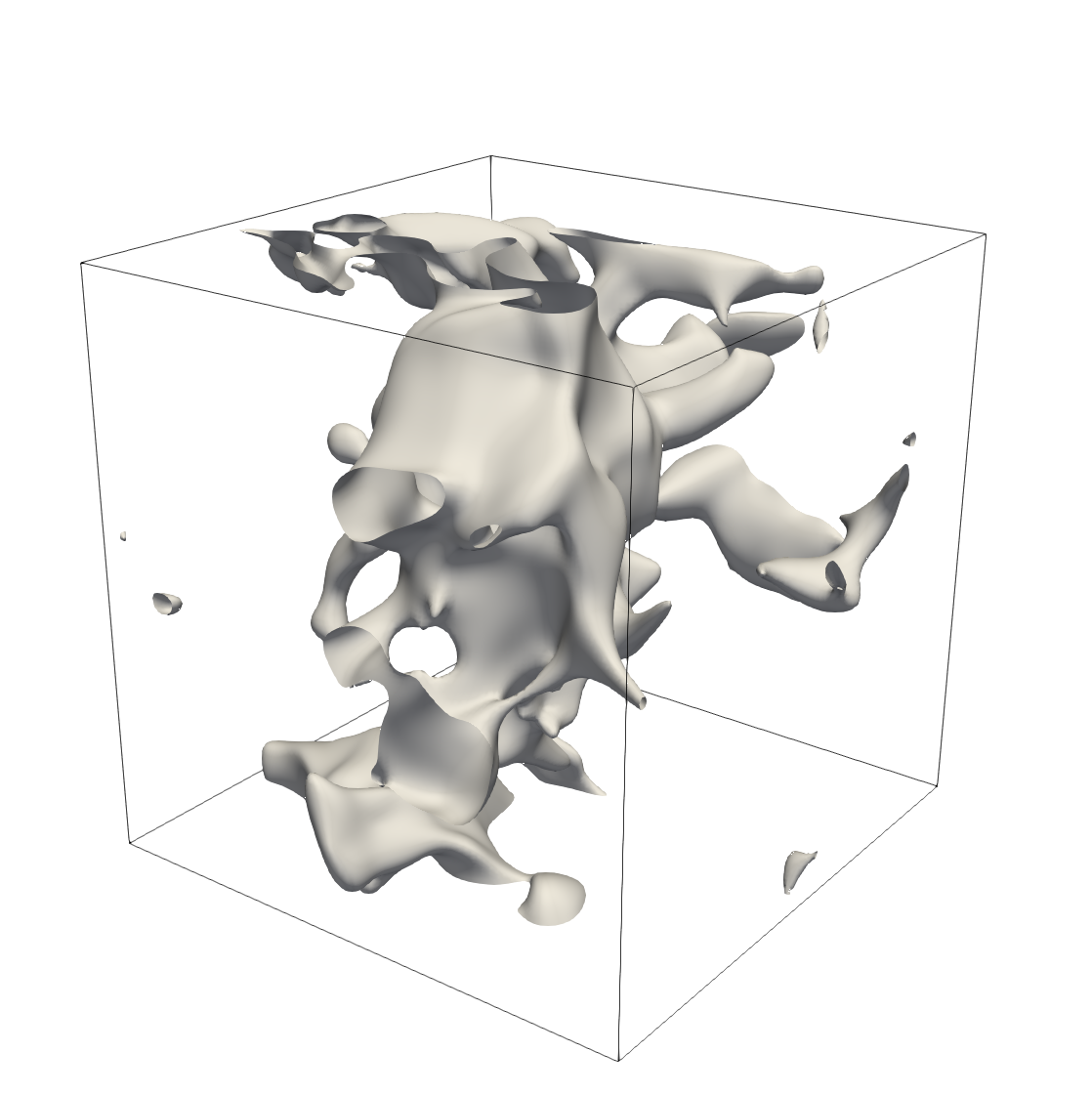}}
\subfigure{\includegraphics[width=0.31\textwidth]{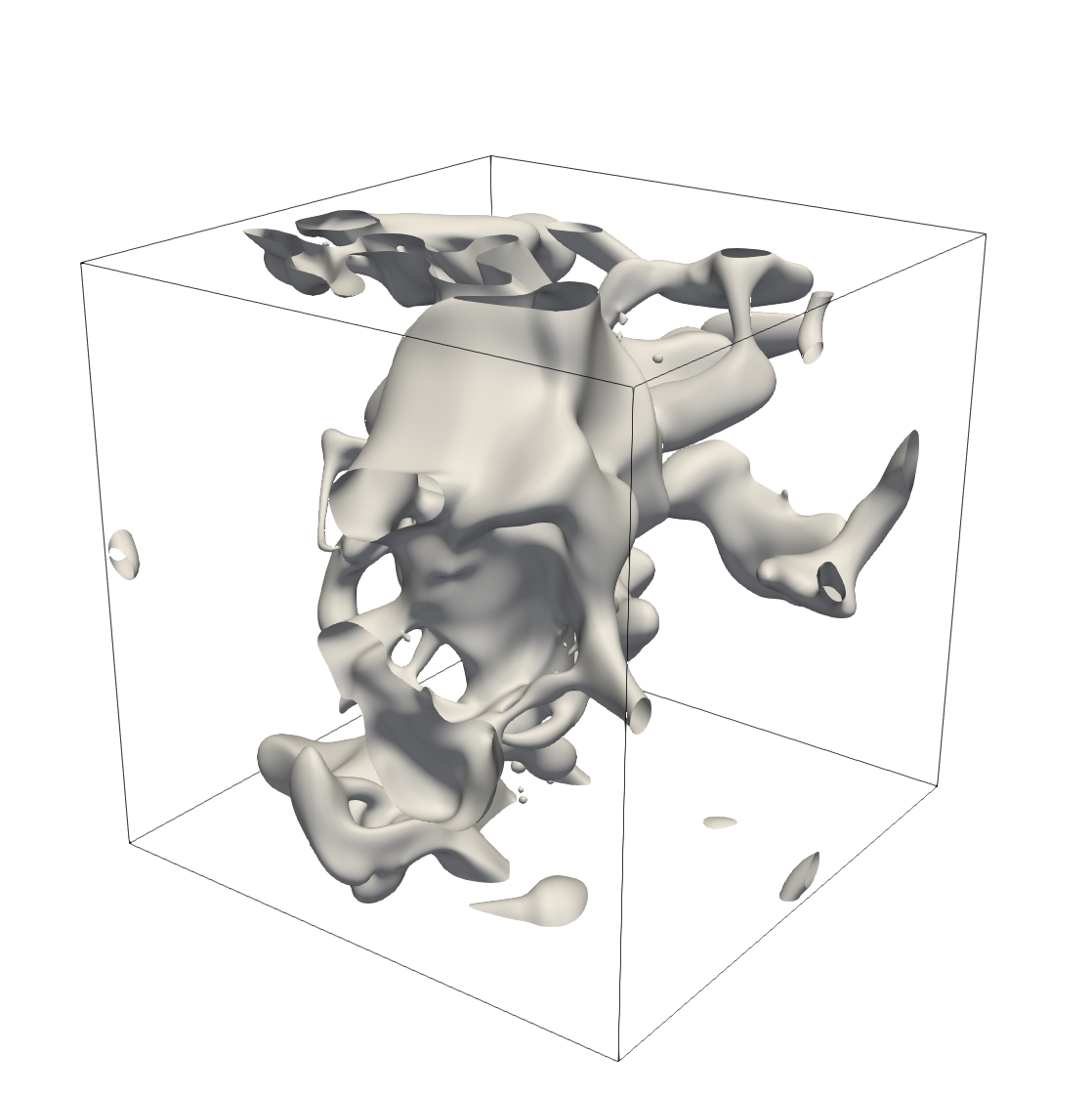}}
\subfigure{\includegraphics[width=0.31\textwidth]{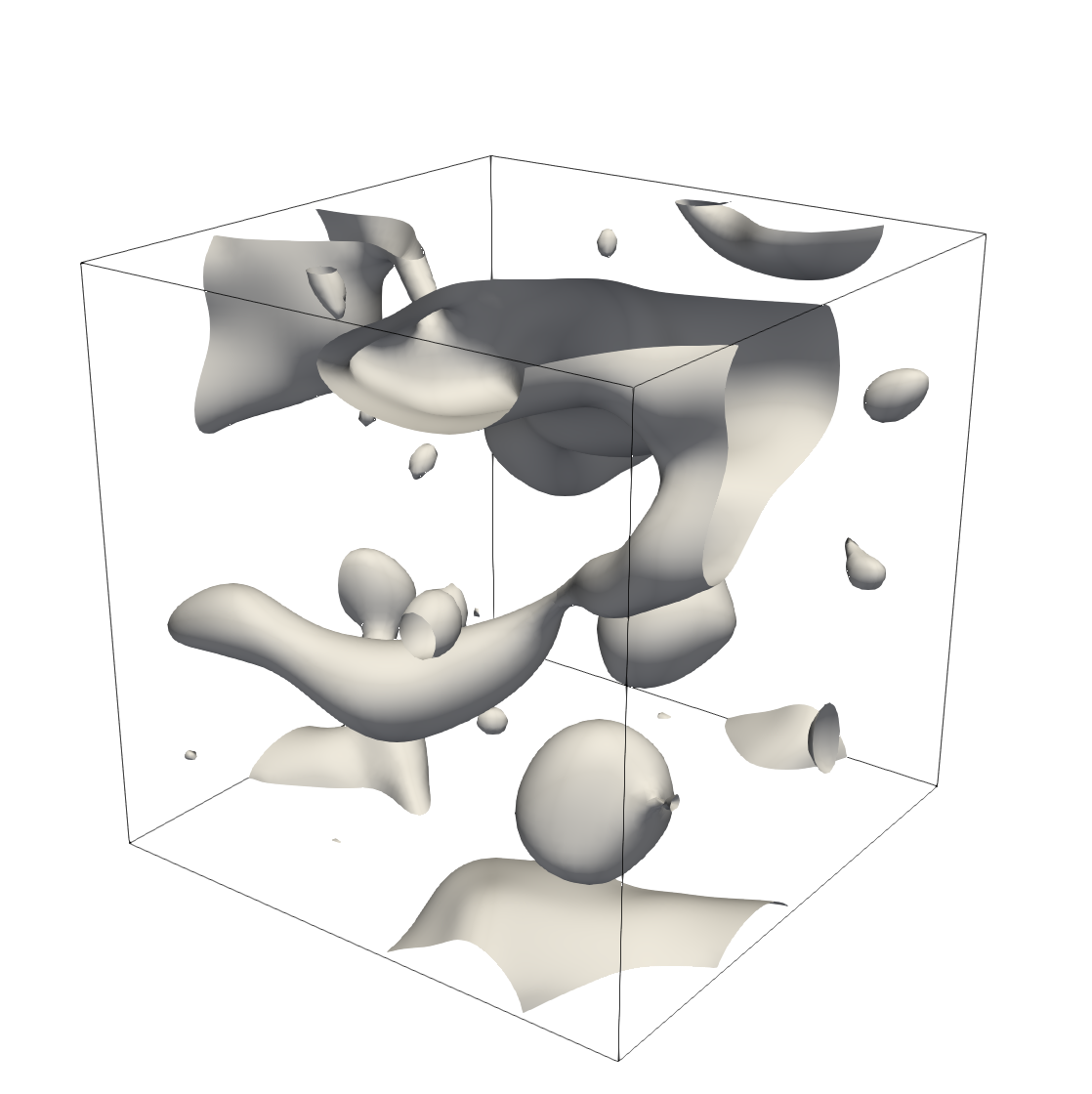}}
\subfigure{\includegraphics[width=0.31\textwidth]{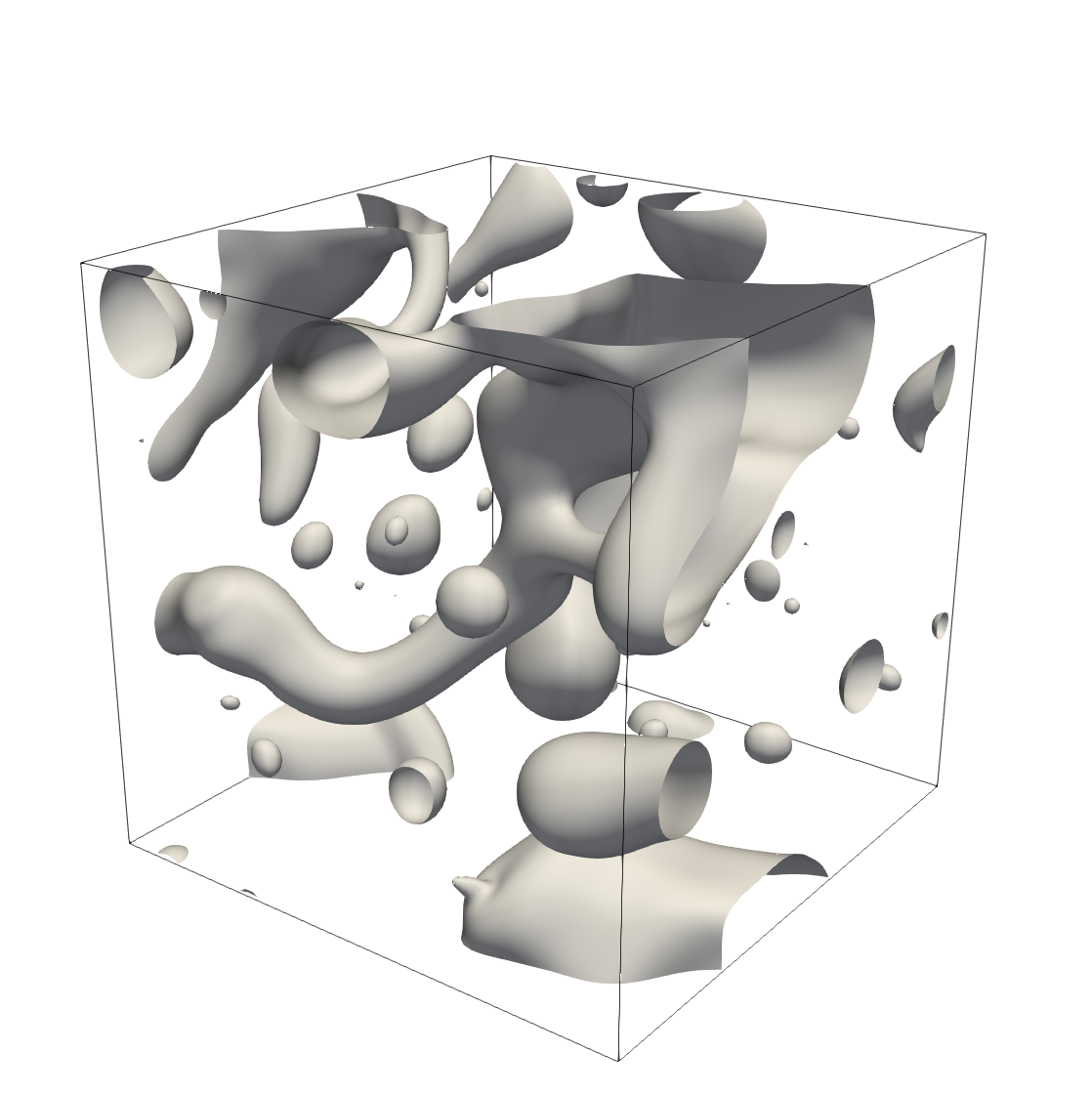}}
\subfigure{\includegraphics[width=0.31\textwidth]{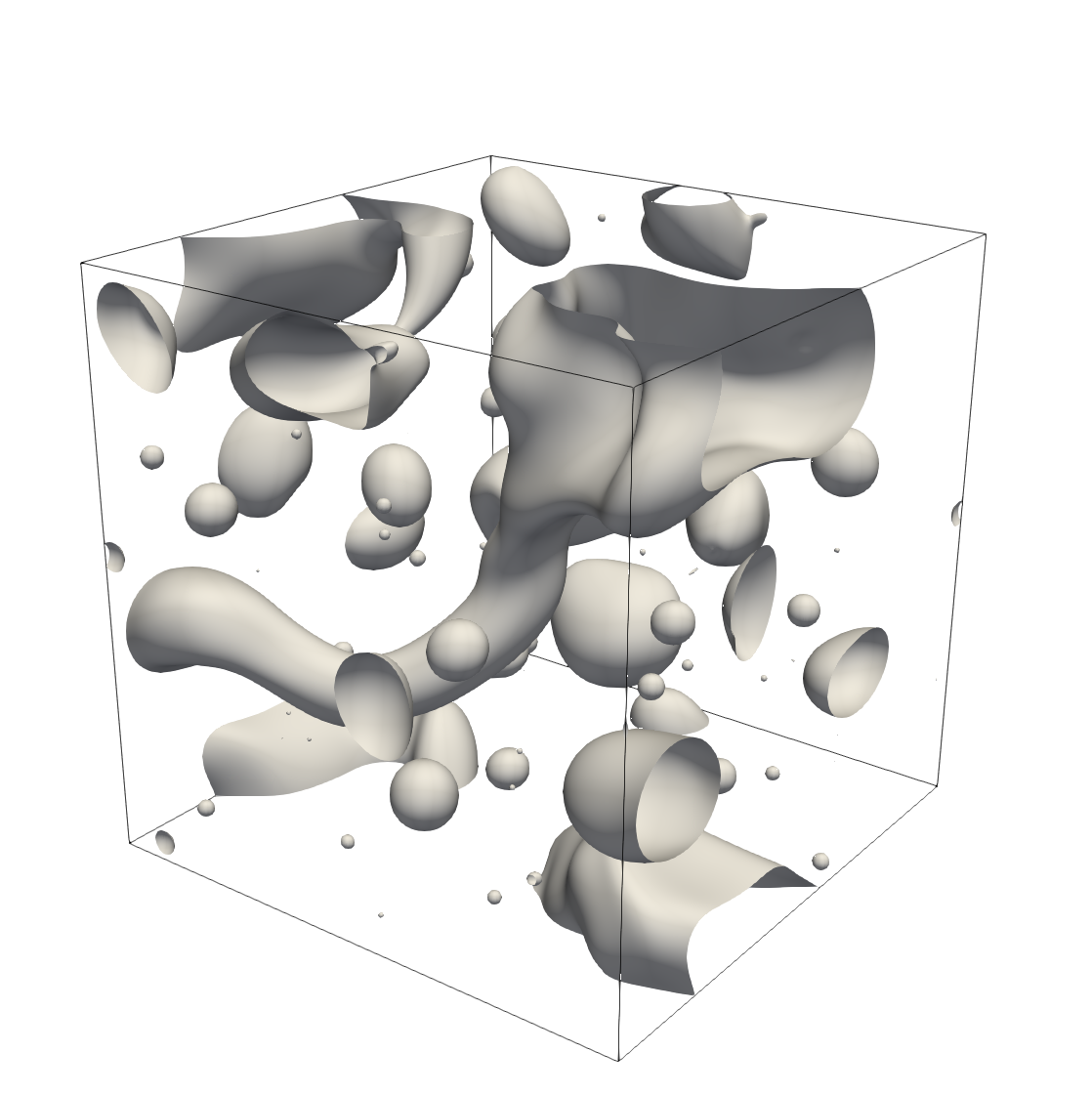}}
\caption{Example of evolution in time for a two-phase drop in decaying HIT comparing LES and DNS resolution. From left to right: LES at $64^{3}$, LES at $128^3$ and DNS. From top to bottom: $t \approx 0.64 \tau_{e}$, $t \approx 1.2 \tau_{e}$ and $t \approx 6.5 \tau_{e}$. Large-Eddy Simulations, in this figure, have been computed using the TM model.}
\label{fig:ex_dns_les}
\end{figure}

For the Large-Eddy Simulations, we take as initial condition the same initial condition as the corresponding DNS coarsened by a factor of $2$ and $4$. The resolution of the LESs, consequently, consists of a total of $64^3$ and $128^3$ DoFs. We show in figure \ref{fig:ex_dns_les} the evolution of a single case considered in this work comparing DNS and LES at different resolutions. The relevant quantities we are interested in predicting for such a case are (i) the kinetic energy spectrum, (ii) the total interfacial area and (iii) the droplet size distribution. As shown in figure \ref{fig:ex_dns_les}, the LES models initially provide a good approximation of the droplet morphology (see first row of figure \ref{fig:ex_dns_les}). As the simulation progresses, however, breakup events generate increasingly small droplets that become under-resolved and are eventually lost in the LES. Nevertheless, LES is expected to capture the overall dynamics of the largest droplets, including their topological changes (see last row of figure  \ref{fig:ex_dns_les}).

\begin{figure}[h!]
\centering
\includegraphics[width=0.99\textwidth]{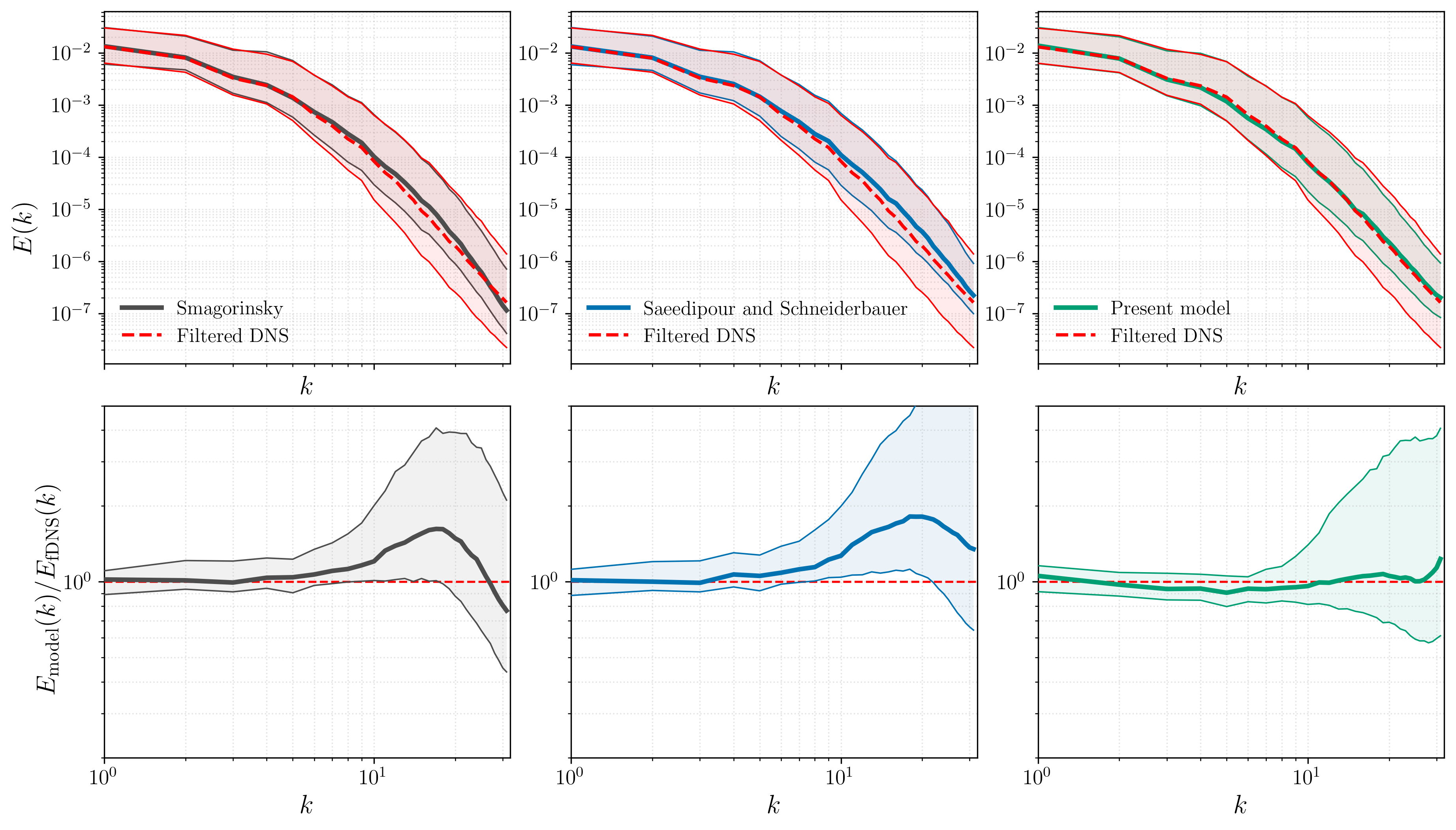}
\caption{Energy spectra (top row) and spectral ratios with respect to the filtered DNS (bottom row) for the Smagorinsky (left), Saeedipour and Schneiderbauer (center), and present (right) models on a $64^3$ grid for the whole dataset. Solid lines and shaded regions indicate the temporal median and $10$th-$90$th percentile range, respectively. The red dashed line denotes the filtered DNS.}
\label{fig:spectra_64}
\end{figure}

\begin{figure}[h!]
\centering
\includegraphics[width=0.99\textwidth]{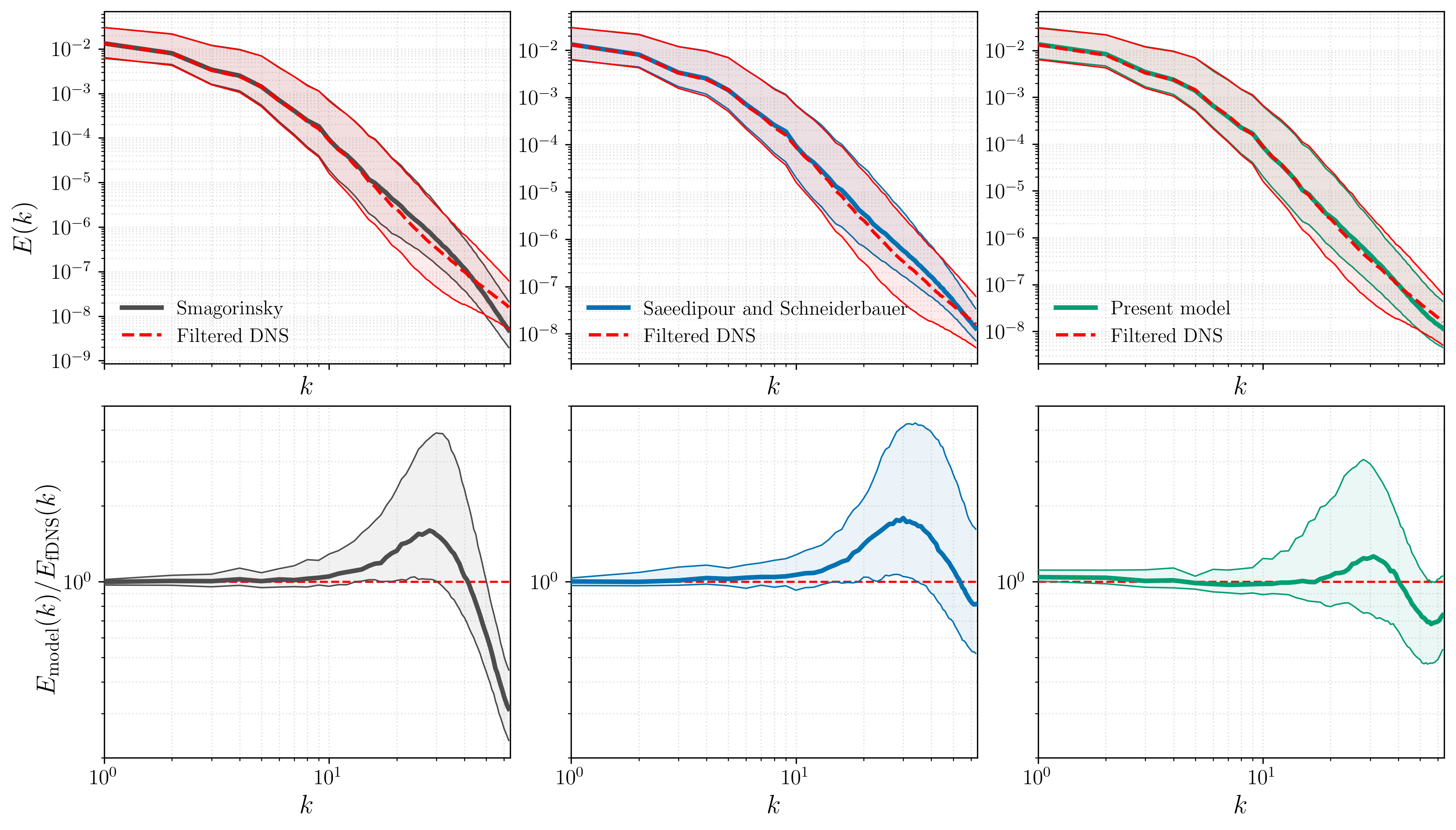}
\caption{Energy spectra (top row) and spectral ratios with respect to the filtered DNS (bottom row) for the Smagorinsky (left), Saeedipour and Schneiderbauer (center), and present (right) models on a $128^3$ grid for the whole dataset. Solid lines and shaded regions indicate the temporal median and $10$th-$90$th percentile range, respectively. The red dashed line denotes the filtered DNS.}
\label{fig:spectra_128}
\end{figure}

In figures \ref{fig:spectra_64} and \ref{fig:spectra_128} we show the kinetic energy spectra and the spectral ratios comparing filtered DNS and the three models herein considered for different resolutions (\ie, LES with $64^{3}$ and $128^{3}$ DoF respectively). In the figures, we include the impact of the different models on the whole dataset by plotting the median predictions of the full ensemble of LES along with $10$th-$90$th percentile ranges. The kinetic energy spectra are in fact computed for all the available trajectories and all available time instances stored during the runs. 


By inspecting the first row of figures \ref{fig:spectra_64} and  \ref{fig:spectra_128} we can notice that the standard Smagorinsky model, although generally performing well, tends to add excessive dissipation at the small scales, in particular at resolution $128^3$. Instead, the correction by Saeedipour and Schneiderbauer tends to inject a slightly larger amount of energy throughout the whole range of scales.

It is worth noting that the correction proposed by Saeedipour and Schneiderbauer is expected to increase the eddy-viscosity. As discussed in~\cite{saeedipour2019new,saeedipour2021favre}, the additional term related to surface tension introduced in equation \eqref{eq:mahdi} makes a positive contribution to the total eddy-viscosity. However, an increase in eddy-viscosity does not necessarily translate into enhanced dissipation at high wavenumbers in the kinetic energy spectrum. This would be the expected trend in a single-phase flow, where the classical SGS stress tensor is the only subgrid-scale closure in the momentum equation. In two-phase flows, however, the situation is slightly different. A larger eddy-viscosity also amplifies the contribution of the surface tension closure, $\tau^{\mathrm{surf}}$, defined in equation \eqref{eq:tausurf}. This term can promote the injection of kinetic energy at small scales~\cite{trontin2010direct,crialesi2022modulation}, potentially counteracting the enhanced dissipation associated with the classical Smagorinsky SGS closure. These competing mechanisms are examined in more detail in Appendix \ref{app:sens}, where we assess the influence of the $\tau^{\mathrm{surf}}$ closure on the main quantities of interest in the present study.

Finally, the present model outperforms both approaches, getting closer to the reference. We expect that the correction based on the under-resolved contributions of the Allen--Cahn terms is responsible for both positive and negative contributions of an implicit surface tension force associated with the regularization terms themselves. In fact, the contribution proposed by Saeedipour and Schneiderbauer is mostly positive, resulting in over-predicted energy across most scales. The additional term related to the Allen--Cahn terms, instead, can take both positive or negative signs which can locally increase or decrease the resulting eddy-viscosity.

We then proceed with a more detailed a-posteriori analysis on the computed eddy-viscosities in the large-eddy simulations. In particular, we are interested in investigating the positive and/or negative contributions of the proposed correction and at which scales these are mostly acting. The behavior of the kinetic energy spectra, in fact, suggests specific mechanisms acting on different length scales.

The first relevant analysis consists in simply observing the values of the eddy-viscosity across the whole dataset by means of solving equations \eqref{eq:nut}, \eqref{eq:nuSmag}, and \eqref{eq:mahdi}. Namely, we investigate the PDFs of $\nu_{t}^{\mathrm{Smag}}$, $\nu_{t}^{\mathrm{SS}}$ and $\nu_{t}^{\mathrm{TM}}$. 

\begin{figure}[h!]
\centering
\includegraphics[width=0.99\textwidth]{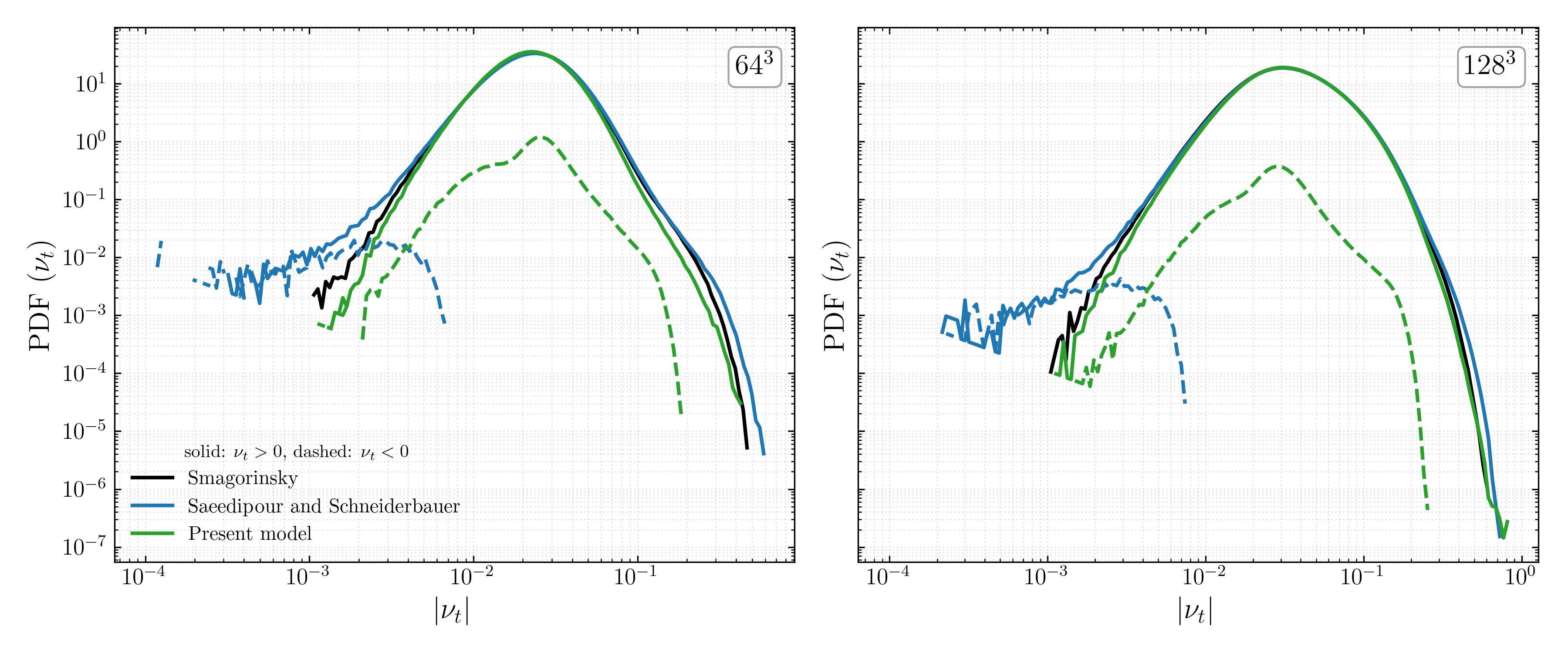}
\caption{PDFs of eddy-viscosities obtained for the three SGS models employed in LES involving $64^3$ (left) and $128^3$ (right) DoF. Solid lines indicate the PDFs for positive values of $\nu_{t}$ while dashed lines indicate the PDFs associated to negative values.}
\label{fig:pdf_nut}
\end{figure}

In figure \ref{fig:pdf_nut} we show the PDF of the three variants of eddy-viscosity across the whole dataset of a-posteriori runs.
First, we can clearly notice that for both resolutions the eddy-viscosity from the Smagorinsky model only takes positive values whereas both $\nu_{t}^{\mathrm{SS}}$ and $\nu_{t}^{\mathrm{TM}}$ can also take negative values. While this is mildly true for $\nu_{t}^{\mathrm{SS}}$, it is more significant for $\nu_{t}^{\mathrm{TM}}$. This is in agreement with the expectation that the additional effect associated with the conservative Allen--Cahn terms in equation \eqref{eq:nut} can yield both negative and positive contributions, sometimes significantly larger than the diffusion-like term considered by Saeedipour and Schneiderbauer.

Looking at the positive tail of the PDF, we notice that indeed $\nu_{t}^{\mathrm{SS}}$ is more likely to take larger values with respect to the Smagorinsky approach, while, instead, the proposed model gives smaller maximum values of eddy-viscosity. This is in agreement with the findings related to kinetic energy spectra: the increase of eddy-viscosity observed in the $\mathrm{SS}$ model leads to an accumulation of kinetic energy at the small scales through the SGS model for unresolved surface tension. In figures \ref{fig:spectra_64} and \ref{fig:spectra_128} we noticed that this leads to a better alignment in terms of power decay of the spectra while, however, missing the magnitude of the Fourier modes for a large section of the spectrum, leading to a general over-prediction of kinetic energy across the spectrum. The Smagorinsky model, instead, providing a smaller eddy-viscosity, gives a spectrum which is in better agreement with the spectrum of the filtered DNS while, however, failing in the trend at small scales, where the kinetic energy spectrum decays significantly faster than the reference. Our proposed model, instead, by further decreasing the eddy-viscosity, retains the good decay properties associated with the $\mathrm{SS}$ model while decreasing the amount of injected energy throughout the spectrum. Finally, we observe that the discrepancies between the models are considerably more pronounced in the coarser case ($64^3$), while they become less evident at the finer LES resolution.

Although positive and negative values of the eddy-viscosity are possible for both the SS and the TM models, in practice, we clip the negative values to avoid anti-diffusion. The following analyses from now on will consider always the clipped version of the eddy-viscosity for both models.

The PDF of the eddy-viscosity gives us some useful information regarding the range and the magnitude of its values in the ensemble of LES considered in this work. However, it clearly gives a partial picture on where these large or small values take place both in physical and spectral space. We are then interested in looking at how the eddy-viscosities resulting from the three models will behave in Fourier space as well. In particular, we are interested in the differences between the SS and TM models.

\begin{figure}[h!]
\centering
\includegraphics[width=0.99\textwidth]{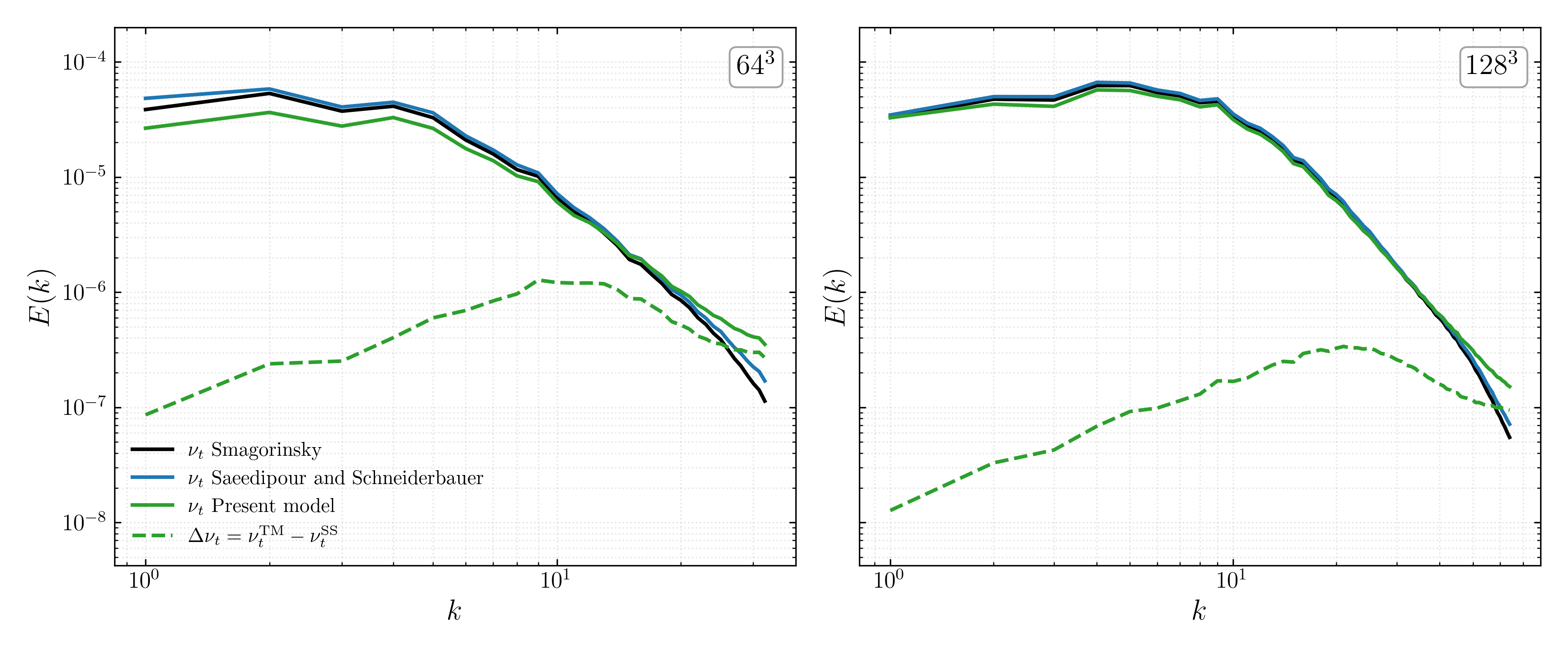}
\caption{Shell-summed power spectrum of eddy-viscosities obtained for the three SGS models employed in LES involving $64^3$ (left) and $128^3$ (right) DoF. The dashed green line indicates the shell-summed power spectrum of the difference between $\nu_{t}^{\mathrm{SS}}$ and $\nu_{t}^{\mathrm{TM}}$.}
\label{fig:spectrum_delta_nut}
\end{figure}

Figure \ref{fig:spectrum_delta_nut} shows the Fourier-space representations of $\nu_{t}^{\mathrm{Smag}}$, $\nu_{t}^{\mathrm{SS}}$, and $\nu_{t}^{\mathrm{TM}}$, together with the difference between the latter two. Specifically, we compute the shell-summed power spectra of the eddy-viscosity fields obtained with the different models. These spectra quantify the distribution of eddy-viscosity fluctuations across spatial scales, thereby indicating the scales at which the different models contribute most strongly.
We can notice some interesting trends on where the eddy-viscosities resulting from the two models are most active. For both resolutions, we observe that $\nu_{t}^{\mathrm{TM}}$ tends to be less active at the large and medium scales while a peak of activity is observed at the small scales. The difference between the two, inspected in Fourier space, tells the same story: the differences are smaller at the large scales and they reach their peak in proximity of the spectral cutoff. In fact, in figures \ref{fig:spectra_64} and \ref{fig:spectra_128} we already observed that the present model is mostly acting at the high wavenumbers, leading to a significant injection of kinetic energy at those scales.

\begin{figure}[h!]
\centering
\includegraphics[width=0.99\textwidth]{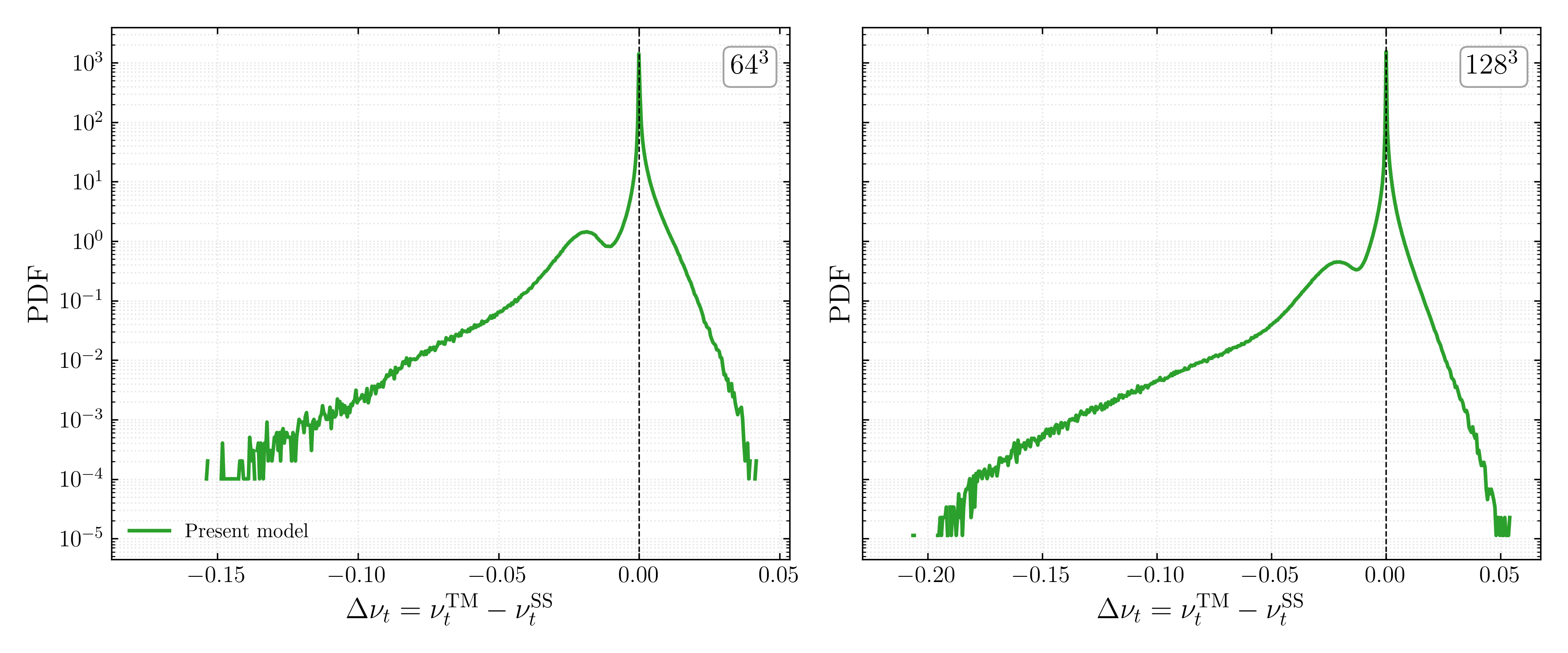}
\caption{PDFs of the difference between $\nu_{t}^{\mathrm{SS}}$ and $\nu_{t}^{\mathrm{TM}}$ for LES involving $64^3$ (left) and $128^3$ (right) DoF.}
\label{fig:pdf_delta_nut}
\end{figure}

Figure \ref{fig:spectrum_delta_nut} provides the information regarding the dominant scales where the eddy-viscosities are the most active as well as the difference between the SS model and its extension herein proposed. However, it does not give information regarding the sign of the difference between the two. In figure \ref{fig:pdf_delta_nut}, instead, we show the PDF of the difference between these two models.
This quantity, therefore, provides an indication of how likely the correction introduced by the proposed model is to increase or decrease the eddy-viscosity predicted by the SS model. Indeed, by inspecting the figure, we can observe, as expected, that a decrease in eddy-viscosity is more likely to take place than an increase when the effect of the conservative Allen--Cahn terms is included. Nevertheless, it is worth highlighting that the probability of an increase, although smaller, is not zero. This indicates that the sign of the contribution of the conservative Allen--Cahn terms depends on the local departure of the interface from its equilibrium state and can therefore be either positive or negative. These different signs reflect the local imbalance between the sharpening and diffusive mechanisms in the conservative Allen--Cahn formulation. It is reasonable to expect both mechanisms to be active throughout the dynamics of such a complex flow.

Finally, in order to have an extensive picture on which scales are the most relevant for the various models, we inspect the different contributions in equation \eqref{eq:nut} in Fourier space. In particular, since this equation is solved with respect to $\nu_t$, we are interested in studying the spectral footprint of the multiplicative factors in front of each contribution. For example, the leftmost term in equation \eqref{eq:nut} is proportional to the eddy-viscosity and to the resolved strain rate $\widetilde{S}_{ij}\widetilde{S}_{ij}$, the second contribution, is instead related to the effect of surface tension via a diffusion-like term (SS formulation) and is still proportional to the eddy-viscosity, while the third is associated to the conservative Allen--Cahn terms. Each of these contributions can be inspected in Fourier space to have a better understanding of their contribution on the resulting eddy-viscosity.

In summary, we want to investigate in Fourier space the following multiplicative factors:

\begin{align}
    T_{1} &= 2 \overline{\rho}\widetilde{S}_{ij} \widetilde{S}_{ij}, \label{eq:T1} \\
    T_{2} &= \frac{\sigma\widehat{\kappa}}{\mathrm{Sc}_{t}} \frac{\partial^2 \overline{\phi}}{\partial x_{i}\partial x_{i}}, \label{eq:T2} \\
    T_{3} &= \sigma \widehat{\kappa} \frac{\partial}{\partial x_{i}}\bigg( \Gamma \bigg(\epsilon \frac{\partial \overline{\phi}}{\partial x_{i}}- \overline{\phi}(1-\overline{\phi})\widehat{n}_{i}\bigg) \bigg)\label{eq:T3}. 
\end{align}

\begin{figure}[h!]
\centering
\includegraphics[width=0.99\textwidth]{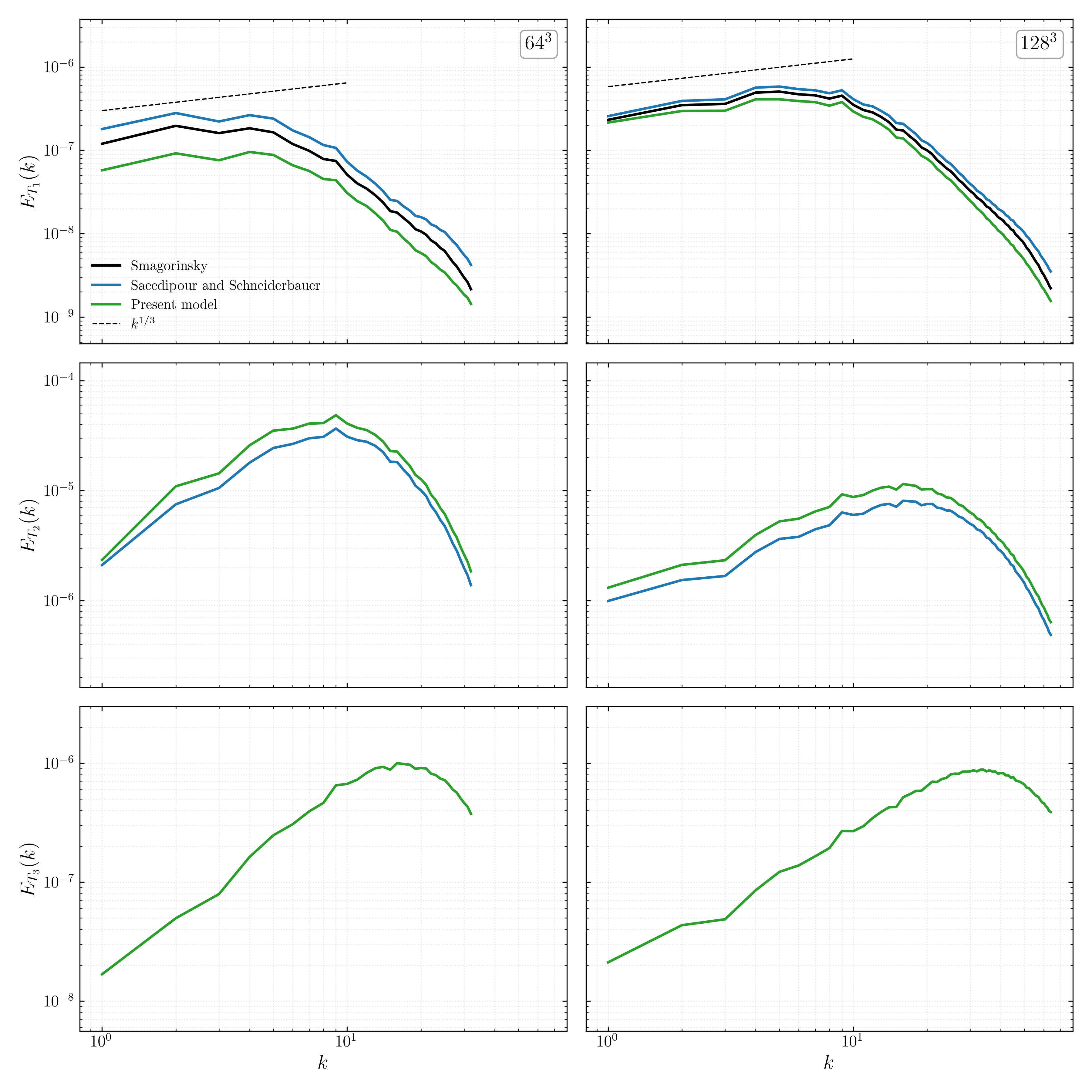}
\caption{Shell-summed power spectrum of terms from equations \eqref{eq:T1}, \eqref{eq:T2} and \eqref{eq:T3} (from top to bottom) obtained for the three SGS models employed in LES involving $64^3$ (left) and $128^3$ (right) DoF.}
\label{fig:T123}
\end{figure}

With these definitions, in fact, equation \eqref{eq:nut} can be written as:
\begin{equation}
    T_{1} \nu_{t} - T_{2} \nu_{t} - T_{3} = \overline{\rho}C_{\varepsilon} \frac{\nu_{t}^{3}}{l_{m}^4}. 
\end{equation}
In figure \ref{fig:T123} we show these three terms in Fourier space. In all the panels, we include all the three models as the above terms can be evaluated for all the different models considered. In fact, notice that the term $T_{3}$, although not included in the computation of the eddy-viscosity for the Smagorinsky and SS model, is still present for all simulations on the right-hand side of the phase field equation (see equation \ref{eq:cdi5}). It is thus relevant to distinguish between when the above terms are active in the governing equations (namely, as closures in the momentum equation for $T_{1}$ or in the phase field for $T_{2}$ and $T_{3}$) or when they are considered in the resolution of equation \eqref{eq:nut}. In fact, all of these terms will be active as closures in the governing equation but not all of them will be included in the computation of the eddy-viscosity, leading to the three different models considered in this work.

Consequently, in the following figures, in order to be consistent with the computation of the eddy-viscosity, we show all the models in the first row as $T_{1}$ is used in the computation of the eddy-viscosity for all models, in the second row we only include the SS and TM models as $T_{2}$ is used only in those models to compute the eddy-viscosity and, finally, in the last row we only show the TM model as $T_{3}$ is included only in the model herein presented.
In the first row of figure \ref{fig:T123}, as $T_{1}$ is proportional to the resolved viscous dissipation, we can notice the classical trend observed for this variable: the profile is quite flat for most of the wavenumbers with a slight increase moving towards small scales. In particular, it is known that the viscous dissipation scales as $k^{1/3}$ as shown in the figure.

The term related to the correction by Saeedipour and Schneiderbauer, shown in the second row of figure \ref{fig:T123}, instead, is acting at significantly smaller scales. This is quite expected, as the laplacian is a particularly localized feature that lives only in proximity of a thin interfacial area between the two phases. This behaviour is consistent with the fact that surface tension primarily affects the kinetic energy dynamics at the smaller, interfacial scales.

Finally, the conservative Allen--Cahn contribution, shown on the third row of figure \ref{fig:T123}, peaks even more into the small scales, showing that this is the region where it acts the most. So, the spectral behavior of the eddy-viscosity shown in figure \ref{fig:spectrum_delta_nut}, which depicts a higher activity at high wavenumbers, can be interpreted as a direct consequence of this term which acts at the same scales.

Another possible way of inspecting the eddy-viscosities obtained for the different models is to see how they differ in proximity of the interface. Clearly, in the case of $\phi=0$ or $\phi=1$ (\ie, constant values and then zero gradients of the phase field), equation \eqref{eq:nut} becomes identical to \eqref{eq:nuSmag}. In other words, far from the interface both the SS and TM models behave like the classical Smagorinsky model.

\begin{figure}[h!]
\centering
\includegraphics[width=0.99\textwidth]{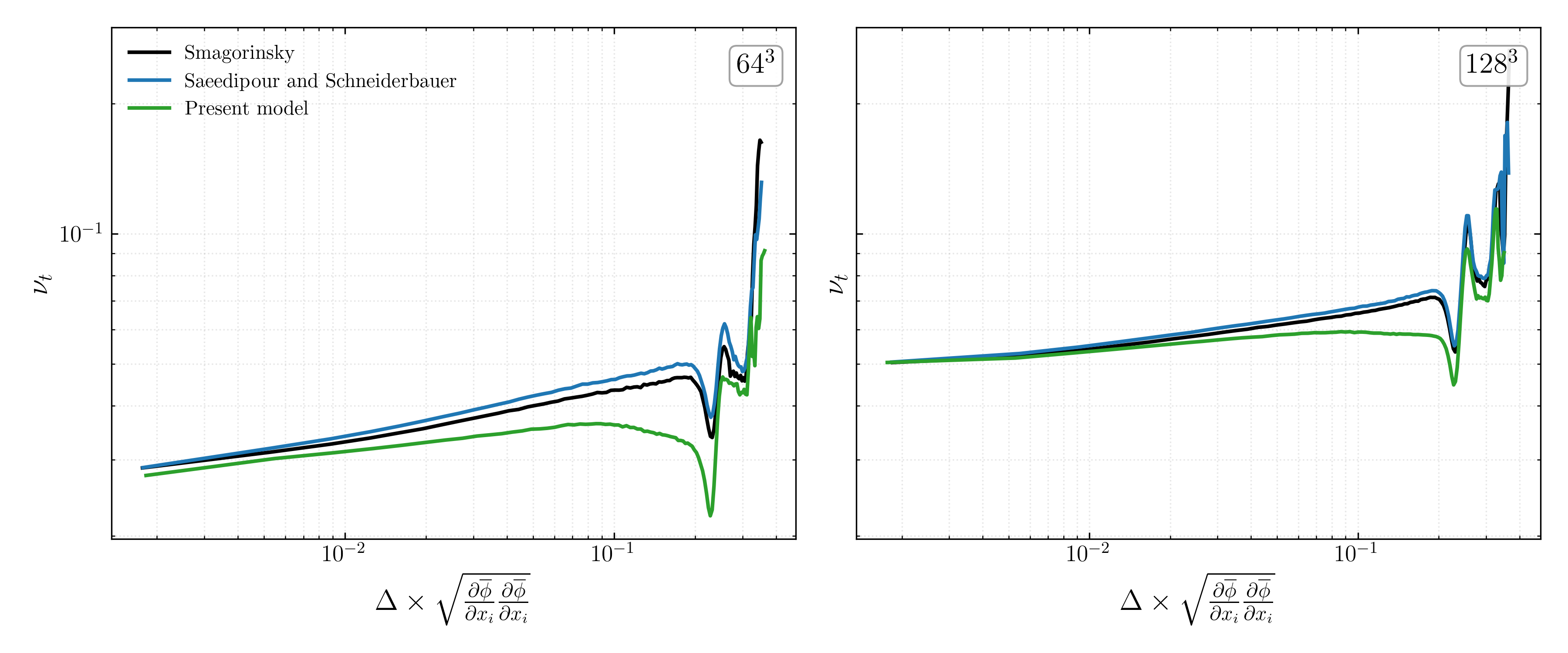}
\caption{Conditional mean of the eddy-viscosities with respect to the gradient of the phase field obtained for the three SGS models employed in LES involving $64^3$ (left) and $128^3$ (right) DoF.}
\label{fig:gradphi}
\end{figure}

In figure \ref{fig:gradphi} we compare the conditional mean of the eddy-viscosities obtained for the three SGS models employed in LES with respect to the gradient of the phase field for both resolutions herein considered.
As discussed above, this viewpoint should highlight the differences among the various models as they differ only in proximity of the interface. In fact, the models are all very similar on the left extreme of both panels with only some mild differences in the coarsest case. In this scenario, as the resolution is particularly coarse, the phase field is rarely exactly equal to $1$ or $0$ (i.e., pure single-phase fluid) in many time instances of the simulation. For the finer grid, instead, we can see a good convergence towards Smagorinsky in this region, as single-phase zones are still abundant. 

As we move away from small values of the gradient of the phase field, we start to notice some differences among the curves. In particular, in agreement with figure \ref{fig:pdf_nut}, the SS model seems to add more eddy-viscosity with respect to the Smagorinsky model for any value of the phase field gradient. The proposed model, instead, decreases the eddy-viscosity, in particular at intermediate values of the gradient (\ie, in proximity of the interface but not exactly at $\overline{\phi}=0.5$).

\begin{figure}[h!]
\centering
\includegraphics[width=0.95\textwidth]{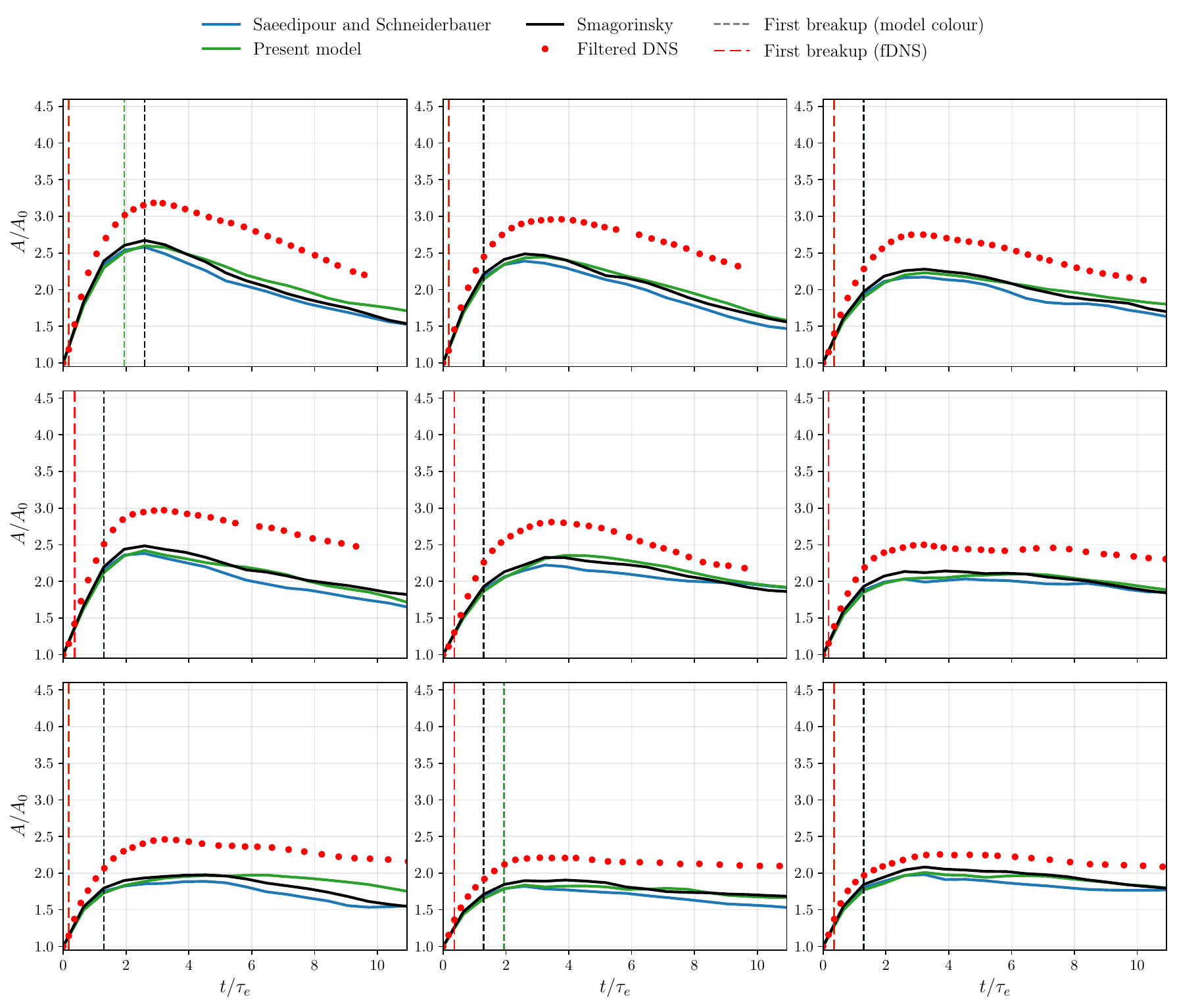}
\caption{Normalized total interfacial area for LESs on a $64^{3}$ grid. From top to bottom, left to right, the plots are ordered from the largest to the smallest Weber number. Vertical lines denote the first time instance where break-up takes place for each model.}
\label{fig:int_area_64}
\end{figure}

\begin{figure}[h!]
\centering
\includegraphics[width=0.95\textwidth]{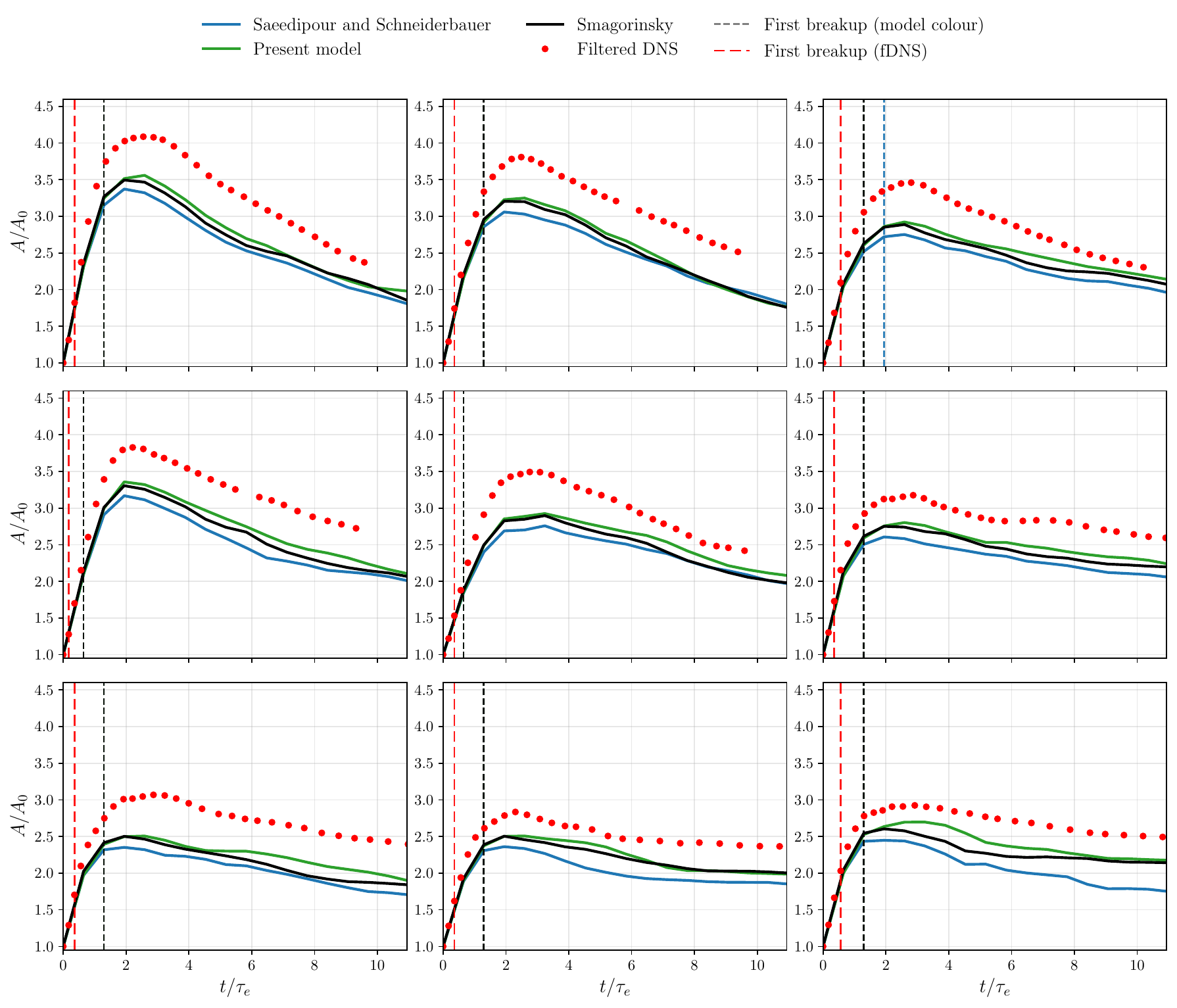}
\caption{Normalized total interfacial area for LESs on a $128^{3}$ grid. From top to bottom, left to right, the plots are ordered from the largest to the smallest Weber number. Vertical lines denote the first time instance where break-up takes place for each model.}
\label{fig:int_area_128}
\end{figure}

The normalized total interfacial area for $9$ LESs is reported in figures \ref{fig:int_area_64} and \ref{fig:int_area_128} for a resolution of $64^3$ and $128^3$ DoFs respectively. We can notice that although all models tend to under-estimate the total interfacial area, the present model is the one which gets closest to the reference (filtered DNS). It is also interesting to notice that before breakup (denoted by vertical lines in the figures) all models perform quite similarly. Only after breakup events start to take place, leading to severe under-resolution of the interfacial dynamics, the impact of the models starts to be visible. The differences between the standard Smagorinsky and the SS model become relevant when an extended region of the computational domain is characterized by non-zero values of curvature and phase field laplacian. This is clearly the case when breakup occurs. The deviations between the SS and TM models, instead, are related to the non-equilibrium state of the interface when breakup takes place. In fact, while for a well-resolved interface the conservative Allen--Cahn terms can be considered close to equilibrium and follow the hyperbolic tangent profile, this is not the case when the interface is severely under-resolved. In fact, it is well known that different types of diffuse interface approaches, although performing similarly in well-resolved cases, tend to differ when droplets break~\cite{huang2024investigation,white2026effects}. Consequently, we believe that the particular interfacial regularization employed in LES should be taken into account in the development of appropriate subgrid scale models.

We must highlight that a loss of interfacial area is not only expected, but inevitable for any two-phase LES calculation involving topological changes due to the fractal nature of interfaces in multiphase turbulence~\cite{hatashita2025priori}. To overcome this, the spray modeling literature have introduced different strategies for predicting and modeling the effect of the subgrid interfacial area, including the so-called $\Sigma$ models that require augmenting the LES governing equations with a transport equation for the subgrid interfacial area density~\cite{lebas2009numerical,collis2027model}. Evaluating such models in conjunction with the herein proposed functional LES model is of significant interest but beyond the scope of the current work.

\begin{figure}[h!]
\centering
\subfigure{\includegraphics[width=0.45\textwidth]{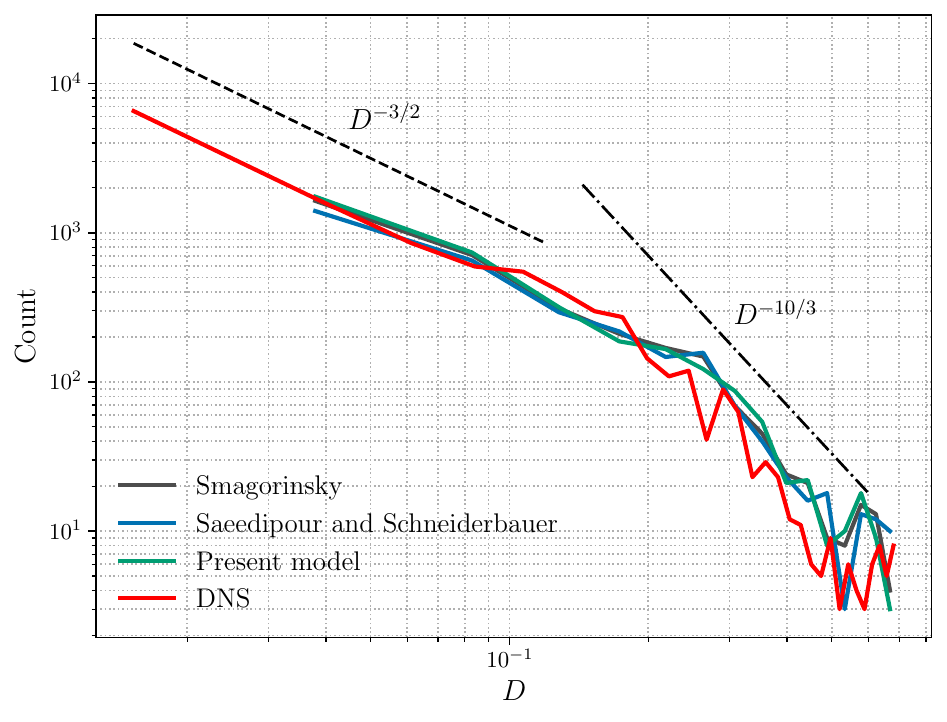}}
\subfigure{\includegraphics[width=0.45\textwidth]{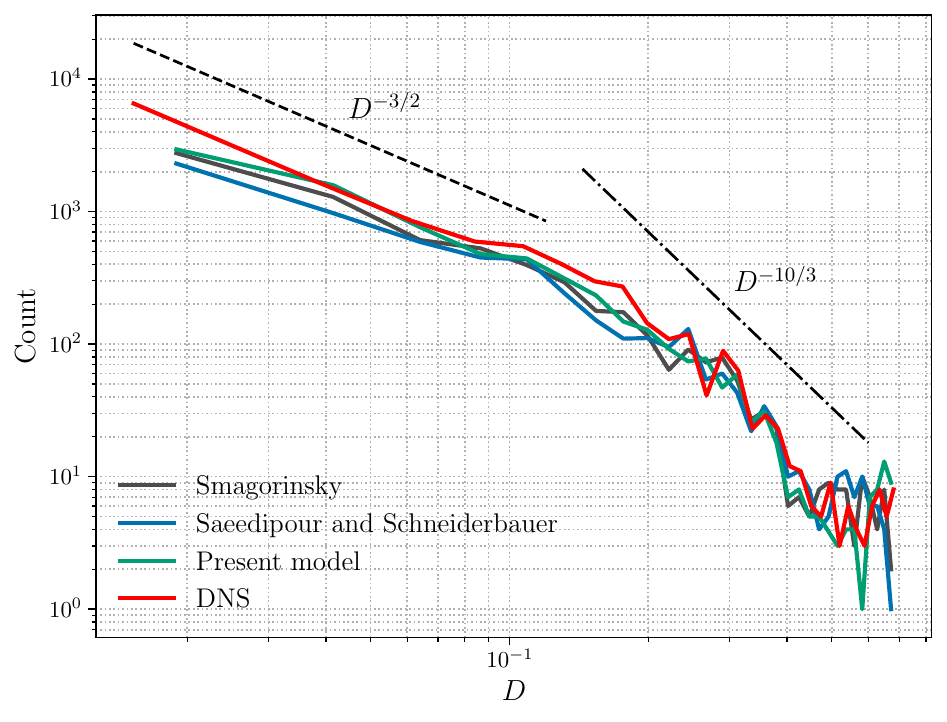}}
\caption{Droplet size distributions obtained with the Smagorinsky, SS, and TM models on $64^3$ (left) and $128^3$ (right) grids. The red line represents the droplet size distribution obtained from the DNS database. The dashed lines indicate the theoretical power-law scalings for the super-Hinze ($D^{-10/3}$) and sub-Hinze ($D^{-3/2}$) regimes. }
\label{fig:dsd}
\end{figure}

In figure \ref{fig:dsd} we report the size distributions of the dispersed interfacial structures. The droplet count is accumulated over the entire dataset and across all time samples following the first breakup, in order to gather as much statistical information as possible from the full ensemble of simulations. All models, including DNS, exhibit a clear agreement with the theoretical power-law scalings in both the super-Hinze and sub-Hinze regimes~\cite{hinze1955fundamentals,garrett2000connection,deane2002scale}. This suggests that the characteristic scaling behavior of the droplet-size distribution is consistently captured across the different modeling approaches.
We can notice, of course, that DNS is able to retain smaller structures with respect to the various LES models. Among those, however, the proposed model is able to resolve more small-scale features compared to the others.

\begin{figure}[h!]
\centering
\subfigure{\includegraphics[width=0.95\textwidth]{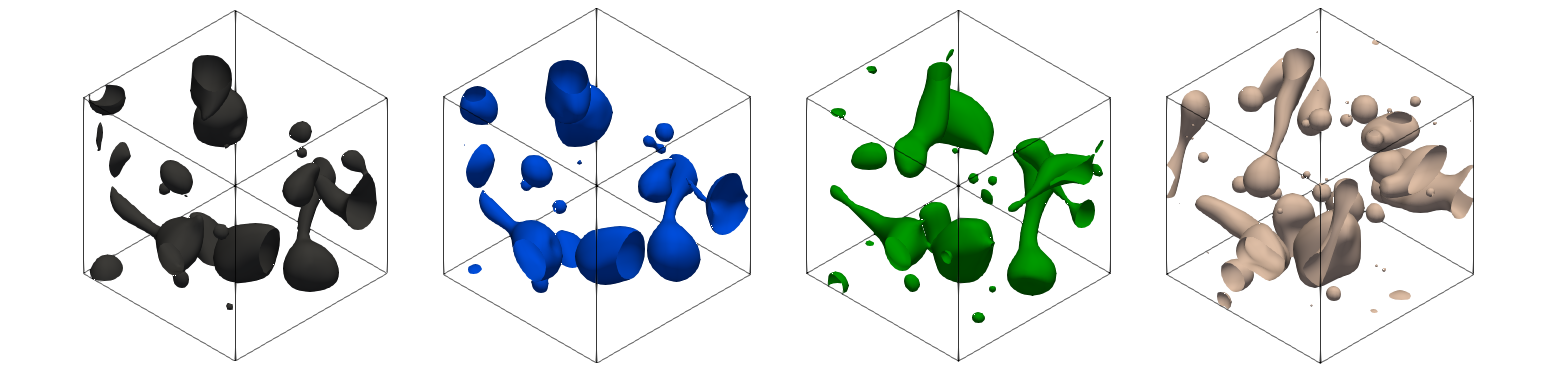}}
\subfigure{\includegraphics[width=0.95\textwidth]{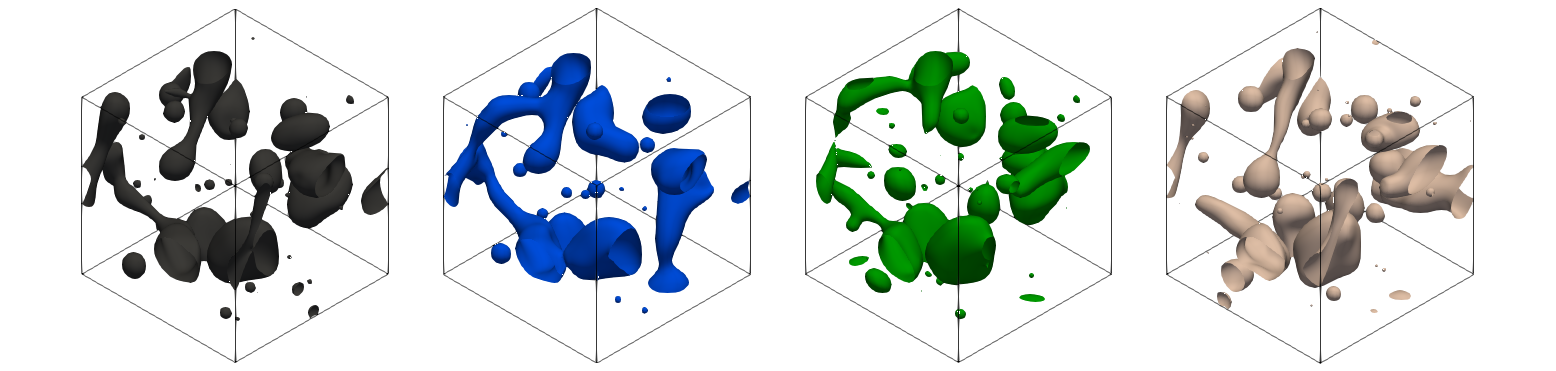}}
\caption{Interface location, identified by the isocontour $\phi=0.5$, for the three LES closures and the DNS at $64^3$ (top) and $128^3$ (bottom) DoF and $t\approx 6.5\tau_e$. The columns show, from left to right, the Smagorinsky, SS, and TM LES models, followed by the DNS.}
\label{fig:ex_les_models}
\end{figure}

Figure~\ref{fig:ex_les_models} shows the instantaneous interface for a single simulation of the LES dataset, obtained with the three models studied here and with DNS, at both resolutions.
We can notice that the present model is able to retain smaller droplets with respect to both the Smagorinsky and SS models. Regarding the comparison between the SS model and the present extension, this is likely due to the increased eddy viscosity of the former, leading to a stronger additional surface tension through $\tau^{\mathrm{surf}}$. This mechanism tends to either promote coalescence between smaller droplets or to prevent breakups, leading overall to larger droplets on average. This is in agreement with previous findings in terms of total interfacial area shown in figures \ref{fig:int_area_64} and \ref{fig:int_area_128} or in terms of droplet size distribution shown in figure \ref{fig:dsd}.

\section{Conclusions} \label{sec:conclusions}
In this work we studied Large-Eddy Simulation of turbulent two-phase flows within the conservative diffuse-interface framework, a setting that has so far received little attention compared with sharp-interface methods such as VOF. We extended the energy-based eddy-viscosity closure of Saeedipour and Schneiderbauer so that it accounts for the conservative Allen--Cahn terms. These terms enter the subgrid turbulent kinetic energy balance through the surface-tension production term, and the resulting eddy viscosity is the root of a cubic equation, which we solve algebraically. The Smagorinsky and Saeedipour--Schneiderbauer models are recovered as the limits of vanishing surface tension and of vanishing Allen--Cahn terms, respectively.

The first result concerns the reference solution. Using a one-dimensional analysis, we showed that, for a diffuse-interface variable, a Gaussian filter of nominal width $m\Delta$ does not produce a profile consistent with the interface thickness prescribed at the coarse level. The optimal filter is instead about five to six times wider than the nominal one (for instance, $m^*\approx 10$ for $m=2$), and it also minimizes the residual of the Allen--Cahn terms. These optimized filters were used to compute the filtered phase field from DNS data, which was subsequently employed in both a-priori analyses (unclosed and closed terms in phase-field advection and surface tension in the momentum balance) and a-posteriori analyses (total interfacial area).

The a-priori analysis based on DNS of droplets in decaying homogeneous isotropic turbulence shows that the unclosed transport term in the filtered phase-field equation remains significantly different from zero for all filter widths considered, indicating the need for an appropriate closure. In contrast, the filtered Allen–Cahn terms are negligible and become even less relevant as the filter width increases. However, this observation does not imply that the Allen–Cahn terms can be neglected in LES. Indeed, the a-posteriori analysis reveals that, when evaluated using the phase-field and velocity fields obtained from the LES, these terms are significantly different from zero. The two analyses therefore provide different information: the a-priori analysis characterizes the behavior of the filtered DNS fields, whereas the a-posteriori analysis assesses the role of the Allen–Cahn terms in the actual LES solution. This distinction highlights why the a-posteriori assessment is essential for determining the relevance of these terms in the LES framework.

In the a-posteriori simulations at $64^3$ and $128^3$, the proposed model gave kinetic energy spectra closer to the filtered DNS than the Smagorinsky model, which tends to over-dissipate at small scales, and than the SS model, which tends to over-predict the energy over most of the spectrum. Compared with the latter, the additional term can take either sign and, on average, lowers the eddy viscosity near the interface, mostly at high wavenumbers and at intermediate values of the phase-field gradient. All models under-estimate the total interfacial area, but the proposed one comes closest to the reference. Before the first breakup the three models behave similarly, and the differences appear once breakup makes the interface severely under-resolved. The differences between the models are larger on the coarser grid. The sensitivity of the results to $C_{st}$ underscores the importance of the surface-tension closure. In particular, increasing $C_{st}$ improves the agreement with the turbulent kinetic energy spectrum, especially at $64^3$, but at the expense of under-predicting the interfacial area. This highlights a trade-off between accurately capturing interfacial geometry and reproducing the turbulent kinetic energy spectrum.

The present study provides a first assessment of the proposed closure for droplets in decaying homogeneous isotropic turbulence, considering unit density and viscosity ratios and a moderate Reynolds number. Several directions remain open for further investigation. An important next step is to assess the model in flows with density and viscosity contrasts, where the effects of density variation and the associated terms in the subgrid kinetic energy balance can be examined. The approach could also be extended to other diffuse-interface formulations, such as Cahn--Hilliard and ACDI, by accounting for their respective interface-regularization mechanisms. Finally, a systematic calibration of the model coefficients, including $C_{st}$ and $\mathrm{Sc}_t$, across different flow configurations and resolutions would help establish their range of applicability and improve the balance between the prediction of turbulent kinetic energy and interfacial geometry.

The main conclusion is that, in diffuse-interface LES, the interface-regularization terms act as an implicit surface-tension contribution at the smallest resolved scales. They should therefore be included in the closure, and not treated only as a numerical device.

\section*{Acknowledgments}
This study was funded by the European Union - NextGenerationEU, in the framework of the iNEST-Interconnected Nord-Est Innovation Ecosystem (iNEST ECS00000043 – CUP G93C22000610007). The views and opinions expressed are solely those of the authors and do not necessarily reflect those of the European Union, nor can the European Union be held responsible for them. NT acknowledge the support by INdAM-GNCS: Istituto Nazionale di Alta Matematica –– Gruppo
Nazionale di Calcolo Scientifico. SM acknowledges start-up funding from KTH Royal Institute of Technology and the Swedish e-science Research Center.

\appendix

\section{Sensitivity analysis on the SGS models coefficients} \label{app:sens}
In the original work by Saeedipour and Schneiderbauer, the closure coefficients were fixed at $C_{st}=6$. Most of the analyses in this work compare the eddy-viscosities that follow from the different formulations, keeping the multiplicative coefficients of the closure terms unchanged. Here, instead, we vary $C_{st}$ and examine how it affects the overall flow dynamics. The aim is to isolate the role of the surface-tension closure and to assess how sensitive the results are to its calibration. We only consider a single simulation for such a detailed analysis instead of the full dataset and we mostly focus on the parameter $C_{st}$ which has a significant impact on the overall approximation.

\begin{figure}[h!]
\centering
\includegraphics[width=0.99\textwidth]{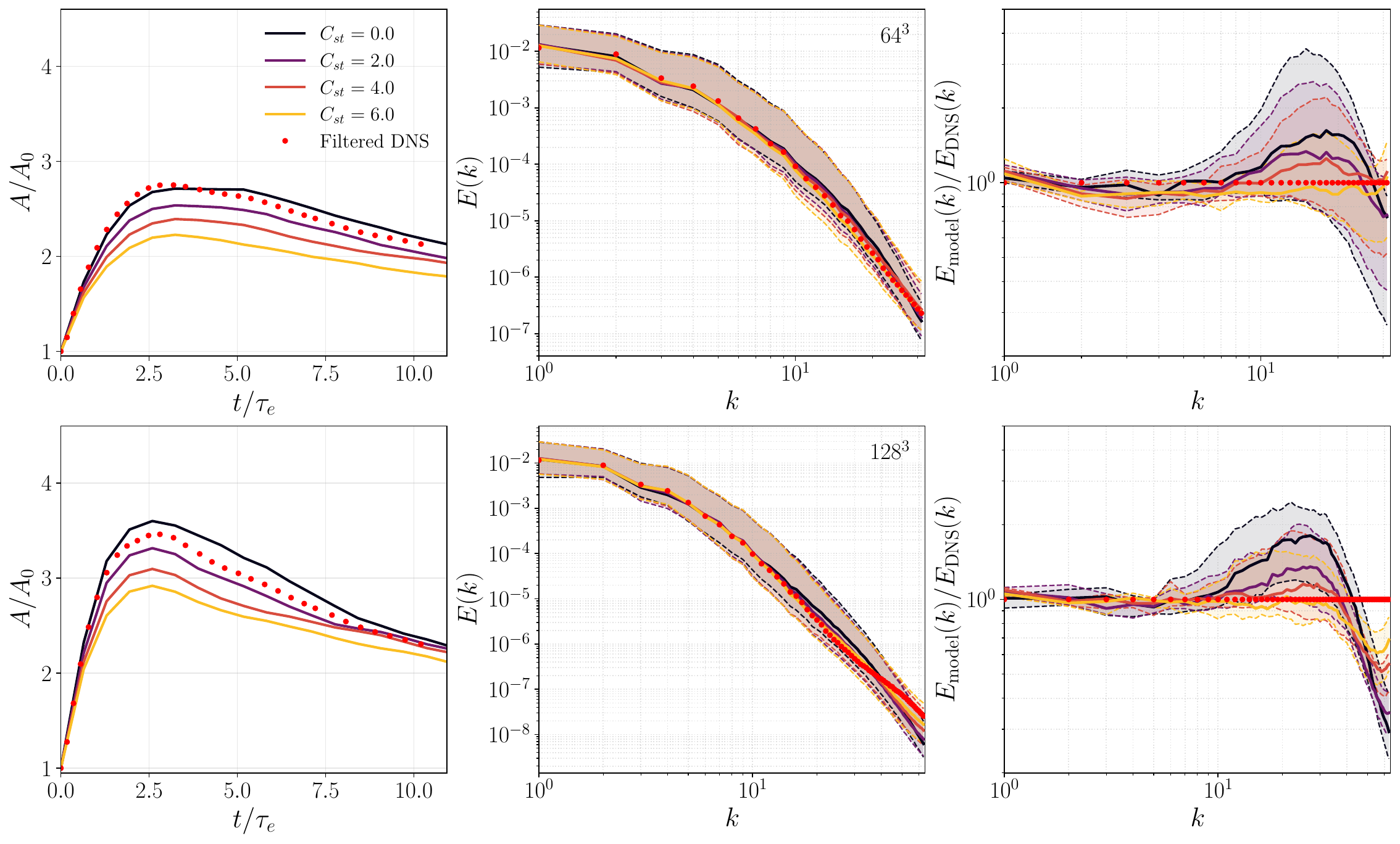}
\caption{Comparison of total interfacial area (left), kinetic energy spectra (center) and spectral ratios (right) for one LES initial condition for different coefficients $C_{st}$ in the surface tension closure at a resolution of $64^{3}$ (top) and $128^{3}$ (bottom). Solid lines and shaded regions indicate the temporal median and $10$th-$90$th percentile range, respectively. The red dashed line denotes the filtered DNS.}
\label{fig:Cst}
\end{figure}

In figure \ref{fig:Cst} we show the total interfacial area, kinetic energy spectra and spectral ratios for one simulation in the dataset for varying values of the coefficient $C_{st}$ within the proposed model at resolution $64^{3}$ and $128^{3}$, respectively. Note that the curves related to $C_{st}=6$ are the ones presented in the previous sections of the work. All the simulations presented in this section have been run using the TM model.
We can notice from the left panel that for increasing values of $C_{st}$ the interfacial area constantly decreases. This is quite expected as increasing $C_{st}$ means adding stronger surface tension forces as dictated by equation \eqref{eq:tausurf}. On the other hand, it seems that the contribution of the unclosed surface tension term is central for accurate predictions of the kinetic energy spectrum (as shown in the central and right panels of the figure). This is also quite expected as the role played by the closure for the surface tension is to inject a certain amount of kinetic energy close to the cutoff. Such an increase, in fact, normally takes place at very high wavenumbers which cannot be adequately resolved far from the DNS limit and it consequently needs to be properly modeled.

The improvement in the kinetic energy spectrum obtained by increasing $C_{st}$ is evident at both resolutions, although its magnitude differs. As expected, the effect of the closure is particularly relevant at the coarser resolution, where it plays a more significant role in recovering an accurate representation of the energy distribution across wavenumbers. In particular, for the $64^3$ case, the right panel of the first row of figure \ref{fig:Cst} shows that, when $C_{st}=0$, the kinetic energy is overestimated at intermediate wavenumbers, while excessive dissipation is observed at small scales. Increasing $C_{st}$ progressively mitigates both effects, promoting a redistribution of energy towards the smaller scales and reducing the overestimation at intermediate wavenumbers.

Overall, the sensitivity analysis reveals a trade-off between the accuracy of the predicted interfacial area and the agreement with the TKE spectrum, both controlled by the choice of $C_{st}$. For values of $C_{st}$ close to zero, the total interfacial area is accurately predicted, but the TKE spectrum exhibits larger discrepancies, particularly at intermediate and high wavenumbers. Increasing $C_{st}$ improves the agreement with the TKE spectrum, as also reflected in the $10$th--$90$th percentile range, which indicates a reduced tendency to overestimate the energy at intermediate wavenumbers and over-dissipate it at small scales. However, this improvement comes at the expense of a less accurate prediction of the total interfacial area. These results highlight the competing effects of the surface-tension closure and the need to balance interfacial area accuracy against the reproduction of the turbulent kinetic energy spectrum when selecting $C_{st}$.

\bibliographystyle{abbrv}
\bibliography{bibexport}

\end{document}